%% file: paper.tex
\documentclass{article}
\usepackage{iclr2027_conference,times}

\input{math_commands.tex}

\usepackage{float}
\usepackage{hyperref}
\hypersetup{hidelinks}
\usepackage{url}
\usepackage{booktabs}
\usepackage{graphicx}
\usepackage{amsmath,amssymb}
\usepackage{microtype}
\usepackage{array}
\usepackage{tabularx}
\usepackage{multirow}
\usepackage{needspace}
\usepackage{enumitem}
\usepackage{pifont}
\usepackage{tikz}
\usetikzlibrary{arrows.meta,positioning}

\newcommand{\Rtwo}{$R^2$}
\newcommand{\Producer}{producer}
\newcommand{\CarryBench}{\textsc{CarryBench}}
\newcommand{\Yes}{\ensuremath{\checkmark}}
\newcommand{\No}{\ensuremath{\times}}
\newcommand{\Partially}{\ensuremath{\circ}}
\newcommand{\Reuse}{\textsc{Source Reuse Share}}

\title{Rethinking Maintainability Evaluation\\for Agent-Generated Code:\\A Multi-Role, Multi-Maintainer Framework}

\iclrfinalcopy
\author{%
  \parbox[t]{\dimexpr\textwidth-2\tabcolsep\relax}{\centering\bfseries
    Mo Chi$^{1*}$, Aochuan Chen$^{1*}$, Chenyi Zi$^{1}$, Peisong Wang$^{1}$, Zhitao Wang$^{2}$,\\
    Luyang Cao$^{2}$, Jun Zhou$^{2}$, Long Wang$^{2}$, and Jia Li$^{1,\dagger}$\\[5pt]
    \normalfont
    $^{1}$The Hong Kong University of Science and Technology (Guangzhou)\\
    $^{2}$WeChat Pay, Tencent%
  }%
}

\begin{document}

\maketitle
\lhead{Accepted at ICLR 2027}

\begingroup
\renewcommand{\thefootnote}{\fnsymbol{footnote}}
\footnotetext[1]{Equal contribution.}
\footnotetext[2]{Correspondence to: Jia Li \textless%
  \href{mailto:jialee@hkust-gz.edu.cn}{\textcolor{blue}{jialee@hkust-gz.edu.cn}}\textgreater.}
\endgroup

\begin{abstract}
Agent-generated code is often the starting point for later work. Functional
correctness tests show whether the current task is done. They do not show how difficult
the next task will be. Existing maintainability benchmarks usually measure one downstream
activity, and most let an agent work on its own output, so the score mixes the artifact
with the worker.
To separate the two, we propose a multi-role, multi-maintainer evaluation framework, instantiated in \CarryBench{}. Nine producer models write repository-scale programs for
13 cases in Python, Go, Rust, and C++, and frozen outputs are evaluated on three
maintenance demands. Each demand is a targeted downstream task under three fixed maintainer
profiles. An observer predicts behavior from source for Analysability, a consumer builder
constructs a new use for Reusability, and a tester writes a black-box test suite for Testability.
Static Modularity is measured on the same source as a traditional proxy. Rankings
agree most across maintainers for Reusability, and less for Analysability and
Testability. Different downstream outcomes produce different producer orderings.
Systematic within-case analysis shows that higher state cohesion need not coincide with
easier downstream work. Ablations of prespecified source-feature blocks find
conditional associations with lexical organization, observable entry-to-result paths,
and behavior localization. Those associations differ across maintenance demands and
maintainer profiles.
\CarryBench{} treats maintainability as the difficulty a fixed downstream
worker experiences on a specified next task over a frozen artifact. It reports that
difficulty for each maintenance demand and each maintainer profile, from the executable
tasks and the source-level associations, without combining those results into a universal score.
\end{abstract}

\section{Introduction}

Large language models now generate repository-scale programs, and the standard way to
evaluate them is functional correctness: compile the program, run a test suite, report a
pass rate \citep{chen2021evaluating,jimenez2024swe,yang2026programbench}. A pass rate
records that the current task is solved. It does not measure how difficult that artifact
is for the maintainer who next takes it as input.

Recent maintainability benchmarks address this gap
\citep{zhu2026needle,chen2026swe,deng2026swe,orlanski2026slopcodebench,wang2025maintaincoder}.
A parallel line of work applies classical static measurements to LLM-generated code
\citep{wang2025maintaincoder,molison2025llmquality} as a shorthand for how maintainable
it will be, including the widely used class-level state cohesion measures
\citep{li1993empirical,chidamber1994suite,briand1997using}.
To measure the difficulty carried into the next piece of work, we hold the artifact
fixed while the downstream work varies, and we hold the downstream worker fixed
while the artifact varies. Maintainability, as used here, is the difficulty
experienced by a fixed downstream worker carrying out a specified next task on a frozen
artifact.

\begin{figure}[htb]
\centering
\begin{tikzpicture}
\node[inner sep=0] (overview) {\includegraphics[width=\textwidth]{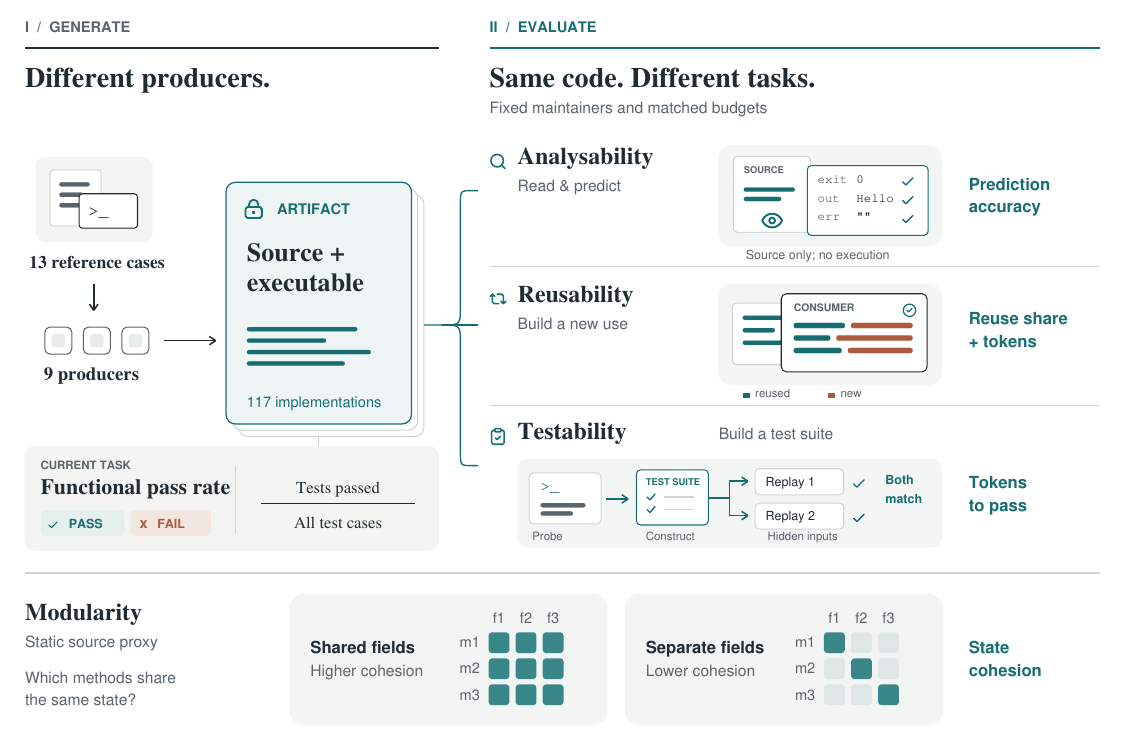}};
\end{tikzpicture}
\caption{Overview of \CarryBench{}: Stage II evaluates frozen outputs through targeted tasks centered on Analysability, Reusability, and Testability, while a static Modularity proxy measures the same Stage I source.}
\label{fig:overview}
\end{figure}

\paragraph{Two limits in current designs.}
The first limit is resolution across maintenance demands. Existing benchmarks evaluate
maintainability through targeted repository edits or broader processes of code evolution, but
the resulting measurements do not directly compare different maintenance demands on the same
frozen artifact. A maintenance task can place several demands on the implementation at once,
making it difficult to observe whether the same code is easy under one maintenance demand but
difficult under another.

The second limit is attribution. NITR \citep{zhu2026needle} evaluates agent-produced edits,
while SWE-CI \citep{chen2026swe}, SWE-Milestone \citep{deng2026swe}, and SlopCodeBench
\citep{orlanski2026slopcodebench} evaluate continued software evolution. MaintainBench
\citep{wang2025maintaincoder} explicitly separates the initial artifact from the downstream
worker: different methods produce the initial code, and a fixed downstream generator adapts it
to changed requirements, with the comparison repeated under a second generator. Its downstream
measurement is centered on requirement adaptation as a whole. \CarryBench{} builds on this
separation by applying multiple targeted tasks to corresponding frozen repositories, making
different maintenance demands separately observable under three fixed
maintainer profiles.\looseness=-1

\paragraph{A multi-role, multi-maintainer framework.}
Our framework defines maintenance tasks around a shared behavioral interface and evaluates each task under multiple maintainer profiles. We instantiate the framework in \CarryBench{} using each program's command-line interface (CLI). This lets us define new roles and tasks around the same interface without modifying the frozen artifact. The two-stage protocol runs over 13
repository-level reimplementation cases from ProgramBench \citep{yang2026programbench}: Stage I
obtains executable artifacts from nine producer models, and Stage II freezes each artifact and
evaluates it with three fixed downstream maintainer profiles under matched protocols and budgets.

\Needspace{9\baselineskip}
Guided by \citet{iso25010}, we evaluate three representative maintenance demands:
Analysability, Reusability, and Testability. For each demand, we define a targeted
downstream task and a corresponding role to perform it (Figure~\ref{fig:overview}). For
Analysability, an observer predicts program behavior from source alone. For Reusability, a
consumer builder constructs a new use around the retained source. For Testability, a tester
constructs an executable black-box test suite.
We also report static Modularity on the same source as a traditional maintainability proxy
built on state cohesion, a classical structural measurement related to code maintainability
\citep{li1993empirical,chidamber1994suite,briand1997using}.

We ask four questions:

\begin{enumerate}[leftmargin=*,itemsep=1pt,topsep=2pt]
    \item With the maintainer fixed, do the outcomes of Analysability, Reusability, and Testability induce consistent producer rankings?
    \item For each maintenance demand, do producer rankings transfer across
    maintainer profiles?
    \item Does static state cohesion agree with the downstream measurements on the
    same artifacts?
    \item Which source structures are associated with each downstream measurement,
    and how do these associations vary across maintainer profiles?
\end{enumerate}

Under a fixed maintainer profile, a producer that ranks highly for one maintenance
demand can rank much lower for another. Across maintainer profiles, agreement
between producer rankings varies by downstream outcome (Section~\ref{sec:task-results}).
The source characteristics associated with downstream performance also vary by
maintenance demand and maintainer profile (Section~\ref{sec:ablation}).
Developers can use our framework to select a producer for the anticipated downstream
work and assess whether the producer ranking transfers to a different maintainer profile.

\section{Related Work}

\paragraph{Maintainability beyond correctness.}
Recent benchmarks treat downstream maintainability as a distinct evaluation target
\citep{zhu2026needle,chen2026swe,deng2026swe,orlanski2026slopcodebench,wang2025maintaincoder}.
NITR \citep{zhu2026needle} adds structural oracles to repository-editing probes across nine
maintainability dimensions and identifies failures that still pass functional tests. Two of
its dimensions are partially related to Reusability and Testability, and another is partially
related to the static Modularity proxy. SWE-CI
\citep{chen2026swe} and SWE-Milestone \citep{deng2026swe} evaluate continuous repository
changes, SlopCodeBench \citep{orlanski2026slopcodebench} tracks structural degradation during
repeated extension, and MaintainBench \citep{wang2025maintaincoder} evaluates adaptation to
changed requirements.

They differ in what the resulting score is about. NITR, SWE-CI, and SlopCodeBench combine
properties of the evolving artifact with the agent performing the later work. MaintainBench
separates the initial artifact from a fixed downstream generator. The present study builds on
that artifact--maintainer separation by evaluating three maintenance demands through separate
downstream tasks on corresponding frozen repositories, each repeated under three fixed
maintainer profiles.

\paragraph{Task-specific neighbors.}
Other benchmarks study activities related to individual maintenance demands.
FEA-Bench \citep{li2025fea}, LibEvolutionEval \citep{kuhar2025libevolutioneval}, and HumanEvo
\citep{zheng2025humanevo} evaluate repository-level feature implementation, version-specific
library use, and evolution-aware generation. Their endpoints are generation outcomes,
whereas Reusability here measures how a fixed maintainer builds a new use from one frozen
artifact. CCISolver \citep{zhong2026ccisolver} and DocChecker \citep{dau2024docchecker}
detect and repair code--comment inconsistency. That covers one documentation channel
relevant to Analysability, and behavior recovery as a whole is a separate measurement. SmellBench
\citep{dinu2026smellbench} evaluates detection and repair of cross-module architectural
smells. It is the closest structural neighbor to the static Modularity proxy.
MiniCode/Librarian \citep{kovacic2025refactoring} studies library design from multiple
independent programs, TEBench \citep{shang2026breaking} studies test-suite evolution after a
code change, and SWE-Refactor \citep{xu2026swe} evaluates behavior-preserving repository
refactoring. These tasks exercise reuse, testing, or structural change, but none freezes
producer artifacts and applies the same downstream maintainer across producers.
Appendix Table~\ref{tab:related-work} compares the design space along the attribution,
separation, and profile axes of comparison.

\Needspace{10\baselineskip}
\section{The \CarryBench{} Evaluation Protocol}
\label{sec:construction}

\CarryBench{} is built in two stages: Stage I produces the artifacts, and Stage II freezes
them and measures how difficult they are for a downstream worker who is held fixed.

\subsection{Stage I: Producing the Artifacts}

Stage I creates the code that the downstream tasks later compare. The 13 repository cases
come from ProgramBench \citep{yang2026programbench}, which supplies pinned open-source
repositories, compiled reference executables, documentation, and reference-derived
behavioral tests.

For each case $x$ and producer model $m$, the \Producer{} receives the compiled reference
program and its documentation. It may probe that program through its public interface but
cannot read the original source or access the Internet. It writes a new codebase intended to
reproduce the reference behavior. The resulting executable is evaluated against the behavioral
tests attached to the case, and its Stage I pass rate records the fraction of tests it passes.
The resulting repository, executable, and evaluation record form one
frozen Stage I artifact $a_{x,m}$, the repository-level unit passed to Stage II.

\subsection{Stage II: Fixing the Maintainer}

Stage I artifacts used by a downstream task are frozen and handed to Stage II: a downstream worker receives the
generated source and only the public input that its own activity requires, while the reference
source, the hidden expected outputs, and the scoring rules stay out of reach. Within an
evaluation panel the maintainer profile, including its model and deterministic decoding
configuration, tool interface, interaction budget, and evaluator are all held fixed, so
artifacts from different producer models go through the same procedure.

Stage II evaluates three maintenance demands through corresponding downstream tasks: an observer
recovers behavior from source for Analysability, a consumer builder builds a new consumer for
Reusability, and a tester constructs an executable black-box test suite for Testability. For downstream task
$t$, a fixed maintainer $d$ and budget $b$ produce the outcome
\begin{equation}
    y_{x,m,t,d}=F_{t}(a_{x,m},d,b),
\end{equation}
where $F_{t}$ is the task-specific evaluator. A static Modularity proxy is computed directly from
the frozen Stage I source. It records how responsibilities are divided among the stateful units.

Two of the three downstream task measurements carry an explicit control against shortcut
solutions: Reusability adds a no-op substitution test against quiet reimplementation, and
Testability requires agreement across two independent source-blind replays. The controls are
described with the downstream tasks that use them.

\subsection{Analysability}

Analysability is evaluated as bounded behavioral recovery: a fixed observer is given a
generated repository and command-line questions, and must predict the exit code, standard
output, and standard error \emph{without running the program}. Reading the source is the only
evidence available. The expected outputs and test assertions are hidden, and repository
inspection is bounded by tool-call and step budgets in the protocol.

The questions are derived from generation tests that every compared artifact passes, so the
comparison holds functional correctness constant. Questions mix difficulty levels, behavior
types, output formats, and argument patterns. Predictions are graded by the original
behavioral oracle, and the Analysability score is the fraction of questions whose exit code,
standard output, and standard error all match. Question counts, budgets, and grading rules are given in
Appendix~\ref{app:protocol-details}.

\Needspace{10\baselineskip}
\subsection{Reusability}

Reusability asks a fixed downstream maintainer to build a new consumer on top of the
generated implementation. The consumer performs a case-specific workflow, such as
aggregating program results or applying a policy. The maintainer receives the frozen
repository and a public consumer requirement, and has up to three submissions. To be accepted, a
consumer must invoke the generated executable and must pass hidden valid workloads together
with malformed-input and schema-invalid controls in each case.

\paragraph{The no-op substitution control.}
Passing those workloads does not yet prove that the consumer uses the generated program. A
consumer that quietly reimplements the behavior would pass them too. The control
replaces the generated executable with a successful no-op and runs the valid workloads
again. An accepted consumer must now fail. A consumer that still passes never depended
on the artifact. It is rejected and receives no reuse credit.

\paragraph{Scoring how much source was reused.}
Executed task-relevant source lines from both the consumer and the invoked artifact are split
into three provenance classes: directly reused lines $D$, adapted lines $A$ covered by an
explicit transformation map to the generated implementation, and new lines $N$. Direct reuse
includes generated-source lines reached through normal artifact invocation as well as unchanged
source reused in the consumer. With $T=D+A+N$, the primary reuse metric is
\begin{equation}
    \Reuse{}=\frac{D+A}{T},
\end{equation}
which measures the provenance of executed task-relevant code. Construction tokens measure the
cumulative interaction cost through the first accepted submission. Together, they characterize
how extensively the consumer builder uses the existing implementation and how much effort it
takes to build an accepted consumer. Construction tokens are
summed from the model interaction record across all attempts through the first accepted submission
and reported alongside \Reuse{}. Line normalization, startup exclusion, token matching,
transformation-map bookkeeping, and outlier review are specified in
Appendix~\ref{app:protocol-details}.

\subsection{Testability}

Testability asks a fixed tester to construct an executable black-box test suite for a generated
program. The tester receives the frozen source, a set of prescribed behavioral scenarios, and
an observation schema covering exit codes, outputs, files, and relations between runs. It
probes the executable through a controlled execution interface, writes a test suite, and
submits that suite for evaluation. The interface exposes the same process controls and
observation fields regardless of the implementation language, and authoring runs under
matched budgets with auxiliary capabilities disabled, so testers face a comparable task
across Python, Go, Rust, and C++.

\paragraph{The two-replay acceptance control.}
A suite that hardcodes whatever output it happened to see would pass a single rerun, so
acceptance requires more than one run. The submitted suite is executed twice in independent
source-blind environments with private inputs. Both runs must be stable and must match
trusted observations produced from the same artifact, after a task-defined canonicalization
that preserves field types and list order. Acceptance requires exact field-level agreement in
both hidden replays. Construction tokens are accumulated across all attempts through the first
submission that reaches this threshold. Probe, harness-run, and tool-interaction budgets, disabled
capabilities, and canonicalization rules are given in Appendix~\ref{app:protocol-details}.

\Needspace{15\baselineskip}
\subsection{Modularity}

Modularity requires no downstream worker: it is measured directly
from the frozen Stage I source by asking how consistently the instance methods of each
stateful unit touch the same fields. Production source is parsed for Python, Go, Rust, and
C++, and each class or struct becomes a method--field matrix. Methods that share fields give
a lower LCOM\textsubscript{HS}, and methods that use disjoint fields give a higher one.

For an eligible unit with $m$ methods and $a$ active fields, let $\mu(A_j)$ be the
number of methods that access field $A_j$. Henderson--Sellers normalized LCOM
\citep{henderson1995object} is computed as
\begin{equation}
    \mathrm{LCOM}_{\mathrm{HS}}=
    \frac{m-\frac{1}{a}\sum_{j=1}^{a}\mu(A_j)}{m-1}.
\end{equation}
The artifact value is the unweighted mean across eligible units. Per-language extraction
rules, unit eligibility, and retained diagnostics are given in
Appendix~\ref{app:protocol-details}.

\subsection{Task Instances}

Analysability and Reusability each use one task instance for each of the 13 cases, while
Testability comprises 12 prescribed task instances over 7 independent cases, with multiple
task outcomes for the same artifact averaged before artifact-level analysis. Each
maintainer profile is used for all three maintenance demands and excludes its corresponding
producer.

\section{Experiments}
\label{sec:experiments}

\subsection{Experimental Setup}

The comparison includes nine Stage I producer models: DeepSeek V4 Flash
\citep{deepseek2026v4flash}, DeepSeek V4 Pro \citep{deepseek2026v4pro}, GLM
5.1 \citep{zhipu2026glm51}, GLM 5.2 \citep{zhipu2026glm52}, HY3
\citep{tencent2026hy3}, Kimi K2.7 Code \citep{kimi2026k27code}, MiniMax M3
\citep{lai2026minimaxsparseattention}, GPT-5.6 Sol \citep{openai2026gpt56}, and
Claude Opus 5 \citep{anthropic2026opus5}.

\begin{figure}[!t]
\centering
\includegraphics[width=\textwidth]{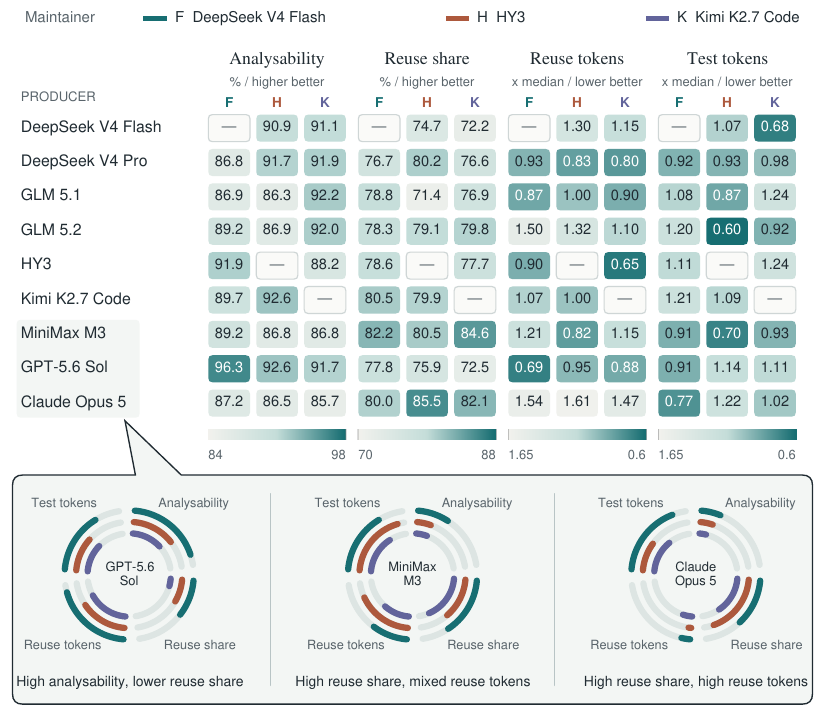}
\caption{Producer-level downstream outcomes. Each cell gives one evaluated
producer--maintainer pair. Dashes exclude self-maintenance. Tokens are multiples of the
maintainer profile's median. Darker cells indicate better values on the displayed
outcome-specific scales. The three portraits repeat selected rows using those scales. A more filled arc is better on that outcome's scale.
Appendix Table~\ref{tab:main-results} also reports static Modularity and Stage~I pass rate.}
\label{fig:outcome-profiles}
\end{figure}

Downstream evaluation uses three fixed maintainer profiles with deterministic
decoding (DeepSeek V4 Flash, HY3, and Kimi K2.7 Code), under the same task protocols and
budgets. Each profile fixes the downstream worker and its interaction configuration, so
artifacts from different producer models are processed under the same conditions. Excluding
the corresponding producer leaves each profile with $13\times8=104$ Analysability and
Reusability evaluations and $12\times8=96$ Testability task runs. Modularity covers all
117 Stage I artifacts, of which 66 contain eligible stateful units.

Outcomes are first summarized per artifact and then averaged equally
across artifacts for each producer and maintainer profile.
Construction tokens are normalized by the median of their own maintainer profile, and
producer--maintainer identity pairs are excluded, so the comparison is between
artifacts.

\subsection{Ranking Agreement}
\label{sec:task-results}

Each maintainer profile induces a producer ranking for every downstream outcome. Analysability
score and source reuse share are ranked from high to low. Construction tokens are ranked from
low to high. A cross-maintainer comparison retains the seven producer models evaluated by
both profiles after their respective self-maintenance results are excluded, and asks whether
the producer ranking for a downstream outcome remains similar when the fixed maintainer
profile changes. Kendall's $\tau_a$
compares the order of every producer pair in the two rankings, counting concordant and reversed
pairs. Exact permutation $p$ values hold one ranking fixed and enumerate all $7!$ orderings of
the other. Within a maintainer profile, cross-demand outcome comparisons use the eight producer models
evaluated for both outcomes.

\Needspace{10\baselineskip}
Figure~\ref{fig:outcome-profiles} shows producer-level outcomes under the three maintainer
profiles. Appendix Table~\ref{tab:main-results} retains exact values, the static Modularity proxy,
and the Stage~I pass rate.
All Reusability and Testability runs eventually reached acceptance, with construction tokens accumulated through the first accepted submission, including earlier attempts.

\paragraph{Finding 1. Producer rankings vary across maintenance demands and maintainer profiles.}
Under each fixed maintainer profile, producer rankings show little average agreement
across maintenance demands (Figure~\ref{fig:outcome-profiles}). For each pair of
downstream outcomes, we rank producers using the artifacts shared by both outcomes
under the same maintainer profile. Across the five cross-demand outcome pairs,
mean $\tau_a$ is $+0.04$ for DeepSeek V4 Flash, $-0.02$ for HY3, and $-0.07$
for Kimi K2.7 Code. The paired case bootstrap gives one-sided 95\% upper bounds
of $0.20$, $0.11$, and $0.02$, respectively.

Across maintainer profiles, mean agreement is highest for the two Reusability outcomes
(Figure~\ref{fig:outcome-profiles}, Table~\ref{tab:pairwise-rank-transfer}).
For source reuse share, $\tau_a$ is $+0.24$ for DeepSeek V4 Flash--HY3,
$+0.62$ for DeepSeek V4 Flash--Kimi K2.7 Code, and $+0.52$ for HY3--Kimi K2.7 Code
(mean $+0.46$). The latter two comparisons have one-sided exact permutation
$p$ values of $0.034$ and $0.068$, respectively. For Reusability construction
tokens, all three pairwise coefficients are positive, with a mean $\tau_a$ of
$+0.49$. The corresponding means are $+0.16$ for the Analysability score and
$-0.02$ for Testability construction tokens. Appendix~\ref{app:summary-outcomes} also reports the six-producer comparison.

\Needspace{12\baselineskip}
\subsection{Source Characteristics and Downstream Performance}
\label{sec:ablation}

We first compare state cohesion with all four downstream outcomes. We then
examine the source-feature blocks prespecified for each maintenance demand.

\begin{figure}[htb]
\centering
\includegraphics[width=\textwidth]{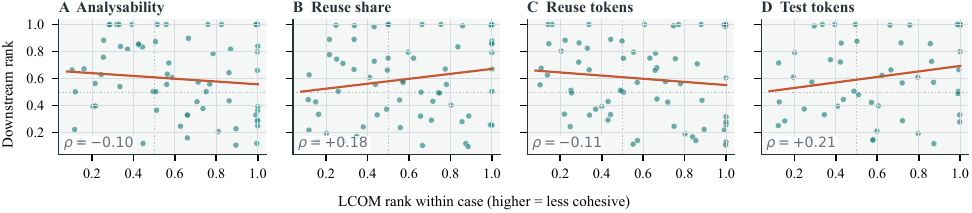}
\caption{Within-case rank comparison between state cohesion and the four downstream
outcomes: the within-case rank of LCOM\textsubscript{HS} (higher = less cohesive) versus
the within-case downstream rank, with rank correlation $\rho$ shown per
panel: (A)~Analysability score, $-0.10$, (B)~Reusability source reuse share, $+0.18$,
(C)~Reusability construction tokens, $-0.11$, and (D)~Testability construction tokens, $+0.21$.
Associations are weak and mixed in sign: state cohesion is not a directional proxy for
downstream outcomes.}
\label{fig:cohesion-counterexample}
\end{figure}

Within cases, rank correlations between LCOM\textsubscript{HS} and the four
downstream outcomes are weak and mixed in direction
(Figure~\ref{fig:cohesion-counterexample}, Appendix~\ref{app:additional-cohesion}).
For \texttt{rhit}, LCOM\textsubscript{HS} favors Claude Opus 5 ($0.500$) over
GLM 5.2 ($0.700$). Yet GLM 5.2's implementation yields a higher Analysability
score and source reuse share and requires fewer Reusability and Testability
construction tokens.

\begin{figure}[htb]
\centering
\includegraphics[width=\textwidth]{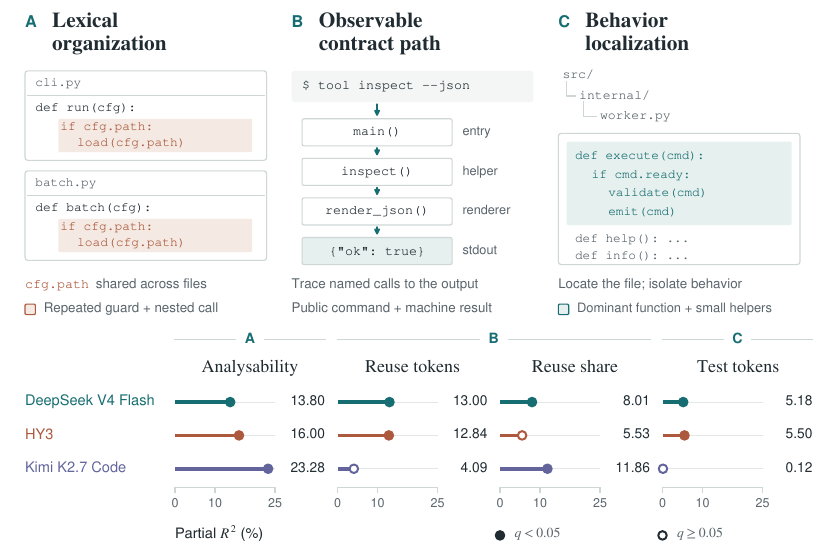}
\caption{Source-feature associations across maintainer profiles. Illustrative source
excerpts show cross-file naming and duplicated control
structure (A), a public command reaching a machine-readable result (B), and behavior
concentrated in a function within a nested source file (C). Matching letters link these
examples to the outcome panels. Each maintainer has one shared row. Lengths, endpoint
positions, and numbers give partial $R^2$ on the same 0--25\% scale, conditional on the
prespecified controls. Filled endpoints indicate $q<0.05$ and hollow endpoints
$q\geq0.05$ (within-outcome Benjamini--Hochberg).
These associations are not causal.
Exact values are in Appendix Table~\ref{tab:feature-signals}.}
\label{fig:source-feature-signals}
\end{figure}

\Needspace{7\baselineskip}
State cohesion measures how methods share fields. Each downstream role
suggests additional source characteristics. The \texttt{rhit} consumer builder,
for example, invokes the executable and combines records returned by multiple
queries (Appendix~\ref{app:example-reusability}). For Reusability, the
observable-contract-path block measures how directly a public command reaches
an observable result. For Analysability, lexical organization captures lexical
density, cross-file naming, duplication, and local control structure. For
Testability, behavior localization captures how difficult it is to locate
externally visible behavior and isolate it for testing.
Figure~\ref{fig:source-feature-signals} illustrates the three blocks.

Each maintainer profile is analyzed separately at the artifact level. The baseline regression
includes case, producer model, language, and the applicable outcome-specific size or correctness
covariate. The full model adds one prespecified feature block, a set of static metrics that
represent the same source characteristic. For artifact $a$, outcome $o$, maintainer $d$, controls
$B_{a,o}$, and feature block $C_a$, the full model is
\begin{equation}
Y_{a,o,d} \sim B_{a,o}+C_a.
\end{equation}
Partial $R^2$ measures the fraction of outcome variation remaining after the baseline controls
that is additionally explained by the feature block:
\begin{equation}
\mathrm{Partial}\ R^2_C =
\frac{R^2(B+C)-R^2(B)}{1-R^2(B)}.
\end{equation}

\Needspace{7\baselineskip}
The three profile panels exclude their producer--maintainer identity pairs. Before fitting,
Analysability aggregates its 50 questions into one score per artifact, and Testability averages
multiple task outcomes for the same artifact. Reusability is already artifact-level. Significance
testing permutes baseline residuals within cases. Benjamini--Hochberg correction is applied to
the block tests for each outcome \citep{benjamini1995controlling}, and leave-one-case-out ranges
show sensitivity to individual cases. Outcome-specific control lists are in
Appendix~\ref{app:statistical-details}. Block compositions are in Appendix~\ref{app:block-catalogue}.

\paragraph{Finding 2. Source features help explain downstream outcomes, with associations that vary across maintenance demands and maintainer profiles.}
For each of the four downstream outcomes, the corresponding feature block in
Figure~\ref{fig:source-feature-signals} explains additional variation beyond the
prespecified controls under at least two of the three maintainer profiles
($q<0.05$, Appendix Table~\ref{tab:feature-signals}).

Lexical organization accounts for 13.80\%--23.28\% of the remaining variation
in Analysability score across all three maintainer profiles (all $q<0.05$).
For Reusability, the observable-contract-path block is associated with both
construction tokens and source reuse share under DeepSeek V4 Flash, with
construction tokens alone under HY3, and with source reuse share alone under
Kimi K2.7 Code ($q<0.05$). Behavior localization accounts for 5.18\% and 5.50\%
of the remaining variation in Testability construction tokens under DeepSeek V4
Flash and HY3, respectively ($q<0.05$), with a near-zero fitted association
under Kimi K2.7 Code (partial $R^2=0.12\%$).

\section{Discussion}

\paragraph{Resolution and attribution.}
The low average agreement between producer rankings across maintenance demands
(Finding~1) supports demand-specific producer selection. Even under the same maintainer
profile, a producer that ranks highly for one maintenance demand can rank considerably
lower for another. Evaluating these demands separately allows the relative performance
of producers to be examined with respect to the anticipated downstream work.

Attribution is particularly relevant when coding agents are evaluated on their own
outputs. In self-maintenance, an agent may benefit from familiarity with its own naming
conventions, source organization, or implementation style. Separating artifact
production from downstream evaluation allows the maintainer profile to be held fixed
across artifacts from different producers. Under this design, downstream task
performance provides a basis for comparing the generated implementations. Repeating the
comparison across maintainer profiles further allows the transferability of producer
rankings to be assessed.

\Needspace{16\baselineskip}
\paragraph{Producer selection.}
The usefulness of agent-generated code extends beyond the task for which it was
produced. Among producers that satisfy the functional requirements, developers can
consider how well their implementations support subsequent maintenance activities.

This consideration is particularly relevant to multi-agent software development, where
specialized agents undertake different software engineering activities. For example,
MAGIS assigns code localization to a Repository Custodian \citep{tao2024magis}, while
MetaGPT and AgentCoder assign test construction to specialized agents
\citep{hong2024metagpt,huang2024agentcoder}.

Practitioners can match their anticipated maintenance demands and maintainer profiles to
the corresponding evaluations. Analysability targets source understanding through
behavioral prediction, Reusability captures the extent and cost of reuse, and
Testability measures test construction effort. These complementary measurements inform
role-specific producer selection. For deployment, practitioners can repeat the
evaluation with their own maintainers, tasks, and budgets.

\paragraph{Code generation and refactoring.}
The associations between source characteristics and downstream performance (Finding~2)
provide a basis for investigating how code generation practices can better support
subsequent maintenance. The prespecified feature blocks identify source properties that
can be examined in studies of code generation, reranking, and behavior-preserving
refactoring.

For example, lexical organization is associated with Analysability score under all three
maintainer profiles. A paired evaluation could examine whether changes in lexical
organization improve behavioral prediction accuracy while preserving program behavior.
The same downstream tasks can be used to evaluate such changes under multiple maintainer
profiles.

\paragraph{Limitations.}
We use one task protocol per maintenance demand across 13 ProgramBench cases
\citep{yang2026programbench}. All maintainers are LLM-based coding agents.
The source-feature analyses are observational (Finding~2).

\Needspace{13\baselineskip}
\section{Conclusion}

We introduce a multi-role, multi-maintainer framework for evaluating the maintainability
of agent-generated code. The framework separates artifact production from downstream
evaluation and enables controlled comparisons across maintenance demands and maintainer
profiles on frozen artifacts.
In \CarryBench{}, producer rankings show little average agreement across maintenance
demands, and cross-maintainer agreement varies by downstream outcome. Prespecified
source-feature blocks explain additional variation in each of the four downstream
outcomes under at least two maintainer profiles.
Our framework extends the evaluation of coding agents beyond the functional correctness
of their outputs to how well those outputs support the work of subsequent maintainers.

\section*{AI use statement}
Generative AI tools were used to assist with benchmark workflow development and inspection,
the design of individual downstream task instances, manuscript drafting and editing, literature
organization, and interpretation of recorded experimental results.
The authors reviewed all AI-assisted work and checked the reported methods, values, and
claims against the experiment artifacts. The authors take responsibility for the final
content of this work, including text and analyses produced with the aid of generative AI.

\section*{Reproducibility statement}
Sections~\ref{sec:construction} and~\ref{sec:experiments} specify the evaluation protocol,
outcome definitions, and analysis procedures. Appendix~\ref{app:protocol-details}
provides the detailed question sampling, task budgets, grading rules, and extraction mechanics,
Appendix~\ref{app:block-catalogue} gives the full statistical specification and the
composition of all prespecified ablation blocks, Appendix~\ref{app:repository-cases}
introduces the selected repository cases, and Appendix~\ref{app:block-details}
provides model-level block results. Appendix~\ref{app:summary-results} retains the complete
producer-level outcome and source-feature summary tables, rank comparisons, and additional
cohesion analysis. The benchmark protocol implementation is available at
\url{https://github.com/IcohM/CarryBench}.

\clearpage
\bibliography{references}
\bibliographystyle{iclr2027_conference}

\section*{Appendix Index}
\small
\renewcommand{\arraystretch}{1.08}
\setlength{\tabcolsep}{3pt}
\begin{tabularx}{\textwidth}{@{}>{\raggedright\arraybackslash}p{1.72in}>{\raggedright\arraybackslash}X>{\raggedleft\arraybackslash}p{.38in}@{}}
\toprule
\textbf{Appendix and section} & \textbf{Contents} & \textbf{Page} \\
\midrule
\multicolumn{2}{@{}l}{\hyperref[app:benchmark-comparison]{\textbf{\ref*{app:benchmark-comparison}\ Benchmark Comparison}}} &
\hyperref[app:benchmark-comparison]{\pageref*{app:benchmark-comparison}} \\
\hyperref[tab:related-work]{Comparison of representative benchmarks} & Design-space axes and coverage. &
\hyperref[tab:related-work]{\pageref*{tab:related-work}} \\
\addlinespace[2pt]
\multicolumn{2}{@{}l}{\hyperref[app:protocol-details]{\textbf{\ref*{app:protocol-details}\ Protocol Implementation Details}}} &
\hyperref[app:protocol-details]{\pageref*{app:protocol-details}} \\
\hyperref[app:details-analysability]{Analysability budget and grading} & Question sampling, inspection and step budgets, grading rules. &
\hyperref[app:details-analysability]{\pageref*{app:details-analysability}} \\
\hyperref[app:details-reusability]{Reusability instrumentation} & Line normalization, startup exclusion, and provenance classes. &
\hyperref[app:details-reusability]{\pageref*{app:details-reusability}} \\
\hyperref[app:details-testability]{Testability budgets and replays} & Probe, harness-run, tool budgets, and replay rules. &
\hyperref[app:details-testability]{\pageref*{app:details-testability}} \\
\hyperref[app:details-modularity]{Modularity extraction} & Per-language state-ownership rules and unit eligibility. &
\hyperref[app:details-modularity]{\pageref*{app:details-modularity}} \\
\addlinespace[2pt]
\multicolumn{2}{@{}l}{\hyperref[app:summary-results]{\textbf{\ref*{app:summary-results}\ Supplementary Summary Results}}} &
\hyperref[app:summary-results]{\pageref*{app:summary-results}} \\
\hyperref[tab:main-results]{Producer-level outcomes} & Complete values underlying the outcome panels. &
\hyperref[tab:main-results]{\pageref*{tab:main-results}} \\
\hyperref[fig:rank-transfer]{Rank comparisons} & Six-producer rank view and pairwise comparison details. &
\hyperref[fig:rank-transfer]{\pageref*{fig:rank-transfer}} \\
\hyperref[tab:feature-signals]{Source-feature summary} & Exact partial $R^2$ and adjusted $q$ values. &
\hyperref[tab:feature-signals]{\pageref*{tab:feature-signals}} \\
\hyperref[app:additional-cohesion]{Additional cohesion analysis} & Methods per unit and residual state-cohesion variation. &
\hyperref[app:additional-cohesion]{\pageref*{app:additional-cohesion}} \\
\addlinespace[2pt]
\multicolumn{2}{@{}l}{\hyperref[app:block-catalogue]{\textbf{\ref*{app:block-catalogue}\ Ablation Block Catalogue}}} &
\hyperref[app:block-catalogue]{\pageref*{app:block-catalogue}} \\
\hyperref[app:statistical-details]{Statistical model and testing} & Regression specification, Partial $R^2$ definition, permutation testing. &
\hyperref[app:statistical-details]{\pageref*{app:statistical-details}} \\
\hyperref[app:catalogue-analysability]{Analysability blocks} & Semantic definitions and components
of the 10 observer-oriented feature blocks. &
\hyperref[app:catalogue-analysability]{\pageref*{app:catalogue-analysability}} \\
\hyperref[app:catalogue-reusability]{Reusability blocks} & Semantic definitions and components
of the 4 consumer-oriented feature blocks. &
\hyperref[app:catalogue-reusability]{\pageref*{app:catalogue-reusability}} \\
\hyperref[app:catalogue-testability]{Testability blocks} & Semantic definitions and components
of the 15 tester-oriented feature blocks. &
\hyperref[app:catalogue-testability]{\pageref*{app:catalogue-testability}} \\
\addlinespace[2pt]
\multicolumn{2}{@{}l}{\hyperref[app:repository-cases]{\textbf{\ref*{app:repository-cases}\ Repository Cases}}} &
\hyperref[app:repository-cases]{\pageref*{app:repository-cases}} \\
\addlinespace[2pt]
\multicolumn{2}{@{}l}{\hyperref[app:block-details]{\textbf{\ref*{app:block-details}\ Model-Level Block Results}}} &
\hyperref[app:block-details]{\pageref*{app:block-details}} \\
\hyperref[tab:block-lexical-organization]{Analysability block} & Lexical-organization component
means and association results. & \hyperref[tab:block-lexical-organization]{\pageref*{tab:block-lexical-organization}} \\
\hyperref[tab:block-observable-contract-path]{Reusability block} & Observable-contract-path means
and association results. & \hyperref[tab:block-observable-contract-path]{\pageref*{tab:block-observable-contract-path}} \\
\hyperref[tab:block-behavior-localization]{Testability block} & Behavior-localization component
means and association results. & \hyperref[tab:block-behavior-localization]{\pageref*{tab:block-behavior-localization}} \\
\hyperref[tab:app-analysability-source_concentration]{Remaining candidate blocks} & Component
means and association results for the remaining prespecified blocks. &
\hyperref[tab:app-analysability-source_concentration]{\pageref*{tab:app-analysability-source_concentration}} \\
\addlinespace[2pt]
\multicolumn{2}{@{}l}{\hyperref[app:task-examples]{\textbf{\ref*{app:task-examples}\ Concrete Downstream Task Examples}}} &
\hyperref[app:task-examples]{\pageref*{app:task-examples}} \\
\hyperref[app:example-analysability]{\ref*{app:example-analysability} Analysability example} & Melody pattern compilation and validation. &
\hyperref[app:example-analysability]{\pageref*{app:example-analysability}} \\
\hyperref[app:example-reusability]{\ref*{app:example-reusability} Reusability example} & Rhit incident-triage consumer. &
\hyperref[app:example-reusability]{\pageref*{app:example-reusability}} \\
\hyperref[app:example-testability]{\ref*{app:example-testability} Testability example} & Tokei streaming and filtering tester. &
\hyperref[app:example-testability]{\pageref*{app:example-testability}} \\
\bottomrule
\end{tabularx}
\normalsize

\setcounter{section}{0}
\setcounter{subsection}{0}
\setcounter{table}{0}
\setcounter{figure}{0}
\setcounter{equation}{0}
\renewcommand{\thesection}{A\arabic{section}}
\renewcommand{\thesubsection}{\thesection.\arabic{subsection}}
\renewcommand{\thesubsubsection}{\thesubsection.\arabic{subsubsection}}
\renewcommand{\thetable}{A\arabic{table}}
\renewcommand{\thefigure}{A\arabic{figure}}
\renewcommand{\theequation}{A\arabic{equation}}
\renewcommand{\theHsection}{A\arabic{section}}
\renewcommand{\theHsubsection}{A\arabic{section}.\arabic{subsection}}
\renewcommand{\theHsubsubsection}{A\arabic{section}.\arabic{subsection}.\arabic{subsubsection}}
\renewcommand{\theHtable}{A\arabic{table}}
\renewcommand{\theHfigure}{A\arabic{figure}}
\renewcommand{\theHequation}{A\arabic{equation}}

\Needspace{13\baselineskip}
\section{Benchmark Comparison}
\label{app:benchmark-comparison}

Table~\ref{tab:related-work} compares representative benchmarks on three axes: what the
score is attributed to, whether the maintainer is held fixed across the artifacts, and how
many such fixed maintainers the comparison is reported under. MaintainBench attributes its
score to the artifact, separates the artifact from the maintainer, and reports two fixed
maintainers on one downstream activity. The other benchmarks in the table rank the coding
agent. \CarryBench{} attributes the score to the artifact, separates the maintainer,
reports under three fixed maintainer profiles, and evaluates the three maintenance demands
through separate downstream tasks on corresponding frozen outputs. The comparison shows how
difficult each artifact is under each maintenance demand and maintainer profile, so both
forms of variation remain observable.

\begin{table}[H]
\caption{Comparison of representative benchmarks. \textbf{Ranks} records what the benchmark's score is attributed to: the coding agent that performed the task, or the artifact under test. \textbf{Sep.}\ is artifact--maintainer separation, that is, whether the downstream work is performed by a worker held fixed across the artifacts being compared. \textbf{Profiles} counts the distinct fixed downstream maintainers under which the comparison is reported, and is not applicable where there is no separated maintainer. For the three maintenance demands and the static Modularity proxy, \Yes{} denotes direct coverage, \Partially{} a related but different task, and \No{} no corresponding endpoint. Analysability, Reusability, Testability, and Modularity are abbreviated as Analys., Reus., Test., and Modul.}
\label{tab:related-work}
\newcommand{\TMark}[1]{\ensuremath{\vcenter{\hbox{$#1$}}}}
\newcommand{\TYes}{\raisebox{-0.35ex}{\ensuremath{\vcenter{\hbox{$\checkmark$}}}}}
\small
\renewcommand{\arraystretch}{1.12}
\setlength{\tabcolsep}{5pt}
\begin{tabular*}{\textwidth}{@{\extracolsep{\fill}}lccccccc@{}}
\toprule
\textbf{Benchmark} & \textbf{Ranks} & \textbf{Sep.} & \textbf{Profiles} & \textbf{Analys.} & \textbf{Reus.} & \textbf{Test.} & \textbf{Modul.} \\
\midrule
\multicolumn{8}{c}{\textit{Single-activity benchmarks}} \\
\midrule
\citet{zhu2026needle} & Agent & \TMark{\times} & --- & \TMark{\times} & \TMark{\circ} & \TMark{\circ} & \TMark{\circ} \\
\citet{chen2026swe} & Agent & \TMark{\times} & --- & \TMark{\times} & \TMark{\times} & \TMark{\times} & \TMark{\times} \\
\citet{deng2026swe} & Agent & \TMark{\times} & --- & \TMark{\times} & \TMark{\times} & \TMark{\times} & \TMark{\times} \\
\citet{orlanski2026slopcodebench} & Agent & \TMark{\times} & --- & \TMark{\times} & \TMark{\times} & \TMark{\times} & \TMark{\circ} \\
\citet{wang2025maintaincoder} & Artifact & \TYes & 2 & \TMark{\times} & \TMark{\times} & \TMark{\times} & \TMark{\times} \\
\citet{dinu2026smellbench} & Agent & \TMark{\times} & --- & \TMark{\times} & \TMark{\times} & \TMark{\times} & \TYes \\
\citet{kovacic2025refactoring} & Agent & \TMark{\times} & --- & \TMark{\times} & \TMark{\circ} & \TMark{\times} & \TMark{\times} \\
\citet{shang2026breaking} & Agent & \TMark{\times} & --- & \TMark{\times} & \TMark{\times} & \TMark{\circ} & \TMark{\times} \\
\midrule
\multicolumn{8}{c}{\textit{Multi-activity benchmark}} \\
\midrule
\textbf{\CarryBench{} (Ours)} & Artifact & \TYes & \textbf{3} & \TYes & \TYes & \TYes & \TYes \\
\bottomrule
\end{tabular*}
\end{table}

\section{Protocol Implementation Details}
\label{app:protocol-details}

This appendix collects the operational details removed from the main text: question
sampling, budgets, grading rules, and extraction mechanics for the three downstream tasks
and the static Modularity proxy. All
settings are held fixed across the artifacts being compared.

\subsection{Analysability budget and grading}
\label{app:details-analysability}

Each case contributes 50 questions sampled toward a mix of 15\% easy, 70\% medium, and 15\%
hard. Difficulty reflects the behavior being exercised, the output structure, the use of
fixtures and files, the output length, and the number of invocations. Sampling is balanced
across behavior types, output formats, generation-test branches, and argument patterns.
The observer may list directories, read
files, and search production source and fixtures. It has five such inspection calls shared
across the whole exam and an overall limit of 200 agent steps. Predictions are graded by
the original behavioral oracle: exit codes must match exactly, and each stream is compared
under the oracle-defined exact, JSON/NDJSON, or trailing-whitespace rule.

\Needspace{12\baselineskip}
\subsection{Reusability instrumentation and provenance}
\label{app:details-reusability}

The accepted consumer is run once more under process-tree instrumentation. Executed source
lines are normalized across languages, excluding comments, structural lines, evaluator code,
and third-party code. Lines reached by a malformed-input startup control form $E_0$, and
lines reached by the valid workloads form $E_{\mathrm{task}}$. Only task-relevant lines
actually reached during valid workloads enter the reuse calculation, including generated-source
lines reached through normal artifact calls. The classification set is
$E_2=E_{\mathrm{task}}\setminus E_0$.

$D$ counts executed generated lines that remain unchanged at their original path, are exact
whole-file copies, or match at least 24 consecutive normalized tokens. $A$ counts executed
generated lines copied into the consumer and then modified, as recorded by the transformation
map. $N$ counts every other executed task-relevant line, including newly written consumer code
and similar-looking code without a mapped source range.

Because unchanged generated-source lines reached through ordinary artifact calls contribute to
$D$, a long execution path could raise the measured share without additional source being
incorporated into the consumer. Source reuse shares were screened for outliers using the
interquartile range (IQR), and high- and low-share outliers were reviewed by human experts.
The review found no high-share outlier driven by a long execution chain through unchanged
artifact code.

\subsection{Testability budgets and replay rules}
\label{app:details-testability}

Before the first submission check, authoring is bounded by 64 tool interactions, 64 controlled
process starts shared by direct probes and harness execution, and 12 local harness runs. The
first rejected check unlocks an additional reserve of 64 tool interactions, 64 process starts,
and 12 harness runs in the same session, giving cumulative ceilings of 128 tool interactions,
128 process starts, and 24 harness runs. At most 12 submission checks are permitted.
Operating-system shell access, networking, container control, compilers, package managers,
and language-specific test frameworks are all disabled. Each submission check runs two hidden
replays in independent source-blind environments with private inputs, and observations are
compared after a task-defined canonicalization that preserves field types and list order.

\subsection{Modularity extraction}
\label{app:details-modularity}

Extraction follows each language's own notion of state ownership. Python classes contribute
instance methods and accesses to receiver-owned fields. Go structs contribute receiver
methods and field selectors. Rust structs contribute methods defined in implementation
blocks. C++ classes contribute inline methods along with methods defined outside the class
declaration. Static members are excluded throughout, and a unit is eligible once it has at
least two instance methods and one accessed instance field. Matrix columns contain fields
accessed by at least 1 method. Unit-level values, parser status, source size, and
measurement coverage are retained with the artifact-level aggregate.

\input{appendix_summary_results.tex}

\section{Ablation Block Catalogue}
\label{app:block-catalogue}

\subsection{Statistical model and testing}
\label{app:statistical-details}

For artifact $a$, outcome $o$, downstream maintainer $d$, outcome-specific controls $B_{a,o}$,
and artifact feature block $C_a$, the full model is
\begin{equation}
Y_{a,o,d} \sim B_{a,o}+C_a.
\end{equation}
The DeepSeek V4 Flash, HY3, and Kimi K2.7 Code panels are fitted separately after excluding
the producer--maintainer identity pair from each panel. The controls
include case, producer model, implementation language, and the outcome-specific size or
correctness covariate where applicable. For a feature block $C$ and baseline controls $B$,
Partial \Rtwo{} is the block's unique explained variation after the controls, expressed as
the fraction of variation remaining after the controls alone:
\begin{equation}
\mathrm{Partial}\ R^2_C =
\frac{R^2(B+C)-R^2(B)}{1-R^2(B)}.
\end{equation}
Analysability aggregates its 50 behavioral questions into a single score per artifact and
uses case, producer-model, and language controls. Reusability is already artifact-level.
For Testability, outcomes from multiple tasks on the same artifact are averaged before the
artifact-level analysis. Significance testing uses within-case residual permutations with
Benjamini--Hochberg correction within each outcome \citep{benjamini1995controlling}, and
leave-one-case-out ranges assess sensitivity to individual cases. Modularity has no
downstream worker to ablate against. Unit method and field counts are analyzed with case,
producer-model, and language controls.

\begingroup
\renewcommand{\texttt}[1]{%
  \ifmmode\mathtt{#1}%
  \else{\ttfamily\def\_{\char95\allowbreak}#1}%
  \fi}

Multiple ablation blocks are prespecified for each maintenance demand, chosen to represent
source characteristics that may affect the corresponding downstream outcome. The semantic
name is the name used in the main text. The formal ID and component list give the exact
mapping to the analysis files. The catalogue contains 10 Analysability blocks, 4
Reusability blocks, and 15 Testability blocks. Metric names denote static quantities
extracted from the frozen Stage I artifact. The three principal blocks are illustrated in
Figure~\ref{fig:source-feature-signals}.

\Needspace{32\baselineskip}
\subsection{Analysability blocks}
\label{app:catalogue-analysability}

For each Analysability block, every listed continuous metric is transformed as
specified in the artifact feature extractor (count metrics use $\log(1+x)$) and
standardized over the artifact panel. The standardized components are aggregated into
a single block score, which enters the baseline model as one additional predictor.
Block-level Partial $R^2$ measures the contribution of this score conditional on the
baseline controls.

\begin{table}[H]
\caption{Analysability block composition.}
\centering
\scriptsize
\setlength{\tabcolsep}{3pt}
\begin{tabularx}{\columnwidth}{@{}>{\raggedright\arraybackslash}p{1.8in}>{\raggedright\arraybackslash}X@{}}
\toprule
Semantic block (formal ID) & Components and interpretation \\
\midrule
Lexical organization (\texttt{lexical\_structure}) & \texttt{comment\_line\_ratio}, \texttt{functions\_per\_kloc}, \texttt{types\_per\_kloc}, \texttt{branches\_per\_kloc}, \texttt{imports\_per\_kloc}, \texttt{duplicate\_line\_ratio}, \texttt{shared\_identifier\_ratio}, \texttt{mean\_identifier\_file\_span}, \texttt{long\_line\_ratio}, and \texttt{max\_indent}. Captures lexical density, cross-file naming, duplication, and local control structure in source. \\
Source concentration (\texttt{source\_concentration}) & \texttt{max\_file\_share}, \texttt{top3\_file\_share}, \texttt{mean\_file\_loc}, \texttt{max\_file\_loc}, and \texttt{source\_file\_count}. Captures the concentration of source volume in a few files. \\
Repository topology (\texttt{project\_topology}) & \texttt{root\_source\_share}, \texttt{source\_dir\_count}, \texttt{max\_source\_depth}, \texttt{max\_file\_share}, and \texttt{top3\_file\_share}. Captures source placement and hierarchy. \\
Structural decomposition (\texttt{structural\_decomposition}) & \texttt{source\_file\_count}, \texttt{functions\_per\_kloc}, \texttt{types\_per\_kloc}, \texttt{mean\_file\_loc}, and \texttt{max\_file\_share}. Captures decomposition across files, functions, and types. \\
Lexical readability (\texttt{lexical\_readability}) & \texttt{comment\_line\_ratio}, \texttt{blank\_line\_ratio}, \texttt{long\_line\_ratio}, \texttt{mean\_line\_length}, \texttt{max\_indent}, and \texttt{duplicate\_line\_ratio}. Captures presentation, nesting, and duplication. \\
Project scale (\texttt{project\_size}) & \texttt{source\_nonblank\_loc}, \texttt{source\_file\_count}, \texttt{source\_dir\_count}, \texttt{function\_count}, and \texttt{type\_definition\_count}. Captures physical artifact size. \\
Entrypoint visibility (\texttt{entrypoint\_visibility}) & \texttt{entry\_file\_count}, \texttt{root\_source\_share}, \texttt{max\_source\_depth}, and \texttt{source\_dir\_count}. Captures how readily an observer can locate program entry points. \\
Support scaffolding (\texttt{support\_scaffolding}) & \texttt{test\_source\_share}, \texttt{doc\_file\_count}, \texttt{manifest\_count}, and \texttt{entry\_file\_count}. Captures explicit navigational and usage scaffolding. \\
Control-flow density (\texttt{control\_flow\_density}) & \texttt{branches\_per\_kloc}, \texttt{max\_indent}, and \texttt{max\_brace\_depth}. Captures local branching and nesting. \\
Cross-file coupling (\texttt{cross\_file\_coupling}) & \texttt{imports\_per\_kloc}, \texttt{shared\_identifier\_ratio}, \texttt{mean\_identifier\_file\_span}, and \texttt{source\_file\_count}. Captures relationships that require reasoning across files. \\
\bottomrule
\end{tabularx}
\end{table}

\subsection{Reusability blocks}
\label{app:catalogue-reusability}

For each Reusability block, every listed metric is standardized over the artifact
panel and retained as a separate column. The columns are residualized against the
case, producer model, programming language, and source-size controls, then tested
jointly as one multivariate block. No arithmetic mean is used to form the block
score. The reported block-level $R^2$ is the joint contribution of its components.

\begin{table}[H]
\caption{Reusability block composition.}
\centering
\scriptsize
\setlength{\tabcolsep}{3pt}
\begin{tabularx}{\columnwidth}{@{}>{\raggedright\arraybackslash}p{1.8in}>{\raggedright\arraybackslash}X@{}}
\toprule
Semantic block (formal ID) & Components and interpretation \\
\midrule
Observable contract path (\texttt{observable\_contract\_path}) & \texttt{command\_direct\_output\_ratio}, \texttt{machine\_renderer\_coverage}, \texttt{branch\_to\_output\_distance\_mean}, and \texttt{observable\_path\_function\_ratio}. Captures how directly a public command reaches an observable result, including direct output and named-helper paths. \\
Public-entry responsibility (\texttt{public\_entry\_observation\_cost}) & \texttt{entry\_loc\_share}, \texttt{entry\_branch\_share}, \texttt{observable\_path\_function\_ratio}, and \texttt{pure\_core\_function\_ratio}. Captures parsing, dispatch, state, behavior, and output work concentrated at the entry. \\
Machine-result contract (\texttt{machine\_result\_contract}) & \texttt{command\_direct\_output\_ratio}, \texttt{output\_function\_ratio}, \texttt{machine\_renderer\_coverage}, and \texttt{format\_route\_replication\_fraction}. Captures explicit result schemas, renderer coverage, and route duplication. \\
Repository navigation layout (\texttt{ecosystem\_navigation\_layout}) & \texttt{root\_source\_share}, \texttt{source\_dir\_count}, \texttt{visible\_file\_count}, \texttt{file\_count}, \texttt{max\_source\_depth}, and \texttt{entry\_file\_count}. Captures source placement, hierarchy, visible surface, and entry exposure. \\
\bottomrule
\end{tabularx}
\end{table}

\Needspace{12\baselineskip}
\subsection{Testability blocks}
\label{app:catalogue-testability}

\begin{table}[H]
\caption{Testability block composition.}
\centering
\scriptsize
\setlength{\tabcolsep}{3pt}
\begin{tabularx}{\columnwidth}{@{}>{\raggedright\arraybackslash}p{1.8in}>{\raggedright\arraybackslash}X@{}}
\toprule
Semantic block (formal ID) & Component and interpretation \\
\midrule
Layout recoverability (\texttt{layout\_recoverability}) & Standardized contrast of \texttt{root\_source\_share}, \texttt{max\_source\_depth}, and dominant-file concentration (the gap between \texttt{max\_file\_share} and \texttt{top3\_file\_share}). Captures how quickly a tester can map the repository. \\
Behavior localization (\texttt{behavior\_localization\_burden}) & Equal directional combination of behavior monolith and layout recoverability. Captures the joint work of locating externally visible behavior and separating it into callable, assertable units of work. \\
Manual output assembly (\texttt{manual\_output\_assembly\_burden}) & Standardized mean of \texttt{machine\_human\_command\_ratio}, \texttt{manual\_serializer\_ratio}, and $\log(1+\texttt{manual\_json\_output\_count})$. Measures manual serialization and machine/human output assembled inside command handlers. \\
Output-boundary leakage (\texttt{output\_boundary\_leakage}) & Mean of standardized \texttt{manual\_serializer\_ratio}, \texttt{machine\_human\_command\_ratio}, and \texttt{direct\_output\_outside\_helper\_ratio}. Measures output that enters command logic instead of a narrow renderer boundary. \\
Input-boundary leakage (\texttt{input\_boundary\_leakage}) & Mean of standardized \texttt{manual\_cli\_outside\_entry\_ratio}, \texttt{manual\_cli\_branch\_share}, \texttt{dispatch\_option\_interleaving\_ratio}, and \texttt{post\_dispatch\_option\_ratio}. Measures parsing and option dispatch distributed beyond the entry. \\
Deep termination (\texttt{deep\_termination\_burden}) & Mean of standardized \texttt{hard\_termination\_outside\_entry\_ratio}, \texttt{hard\_termination\_mixed\_logic\_ratio}, and \texttt{hard\_termination\_branch\_share}. Measures exits, panics, or fatal termination in deep branching. \\
Hidden context (\texttt{hidden\_context\_burden}) & Mean of standardized \texttt{hidden\_context\_function\_ratio}, \texttt{hidden\_context\_file\_ratio}, and \texttt{hidden\_context\_seam\_deficit}. Measures dispersed environment, filesystem, process, time, and other implicit context. \\
Effect-boundary entanglement (\texttt{effect\_boundary\_entanglement}) & Mean of standardized \texttt{effect\_mixed\_logic\_ratio}, \texttt{effect\_branch\_share}, and one minus \texttt{effect\_seam\_parameter\_ratio}. Measures decision-heavy functions that mix external effects with core behavior. \\
Entry-core entanglement (\texttt{entry\_core\_entanglement}) & Mean of standardized \texttt{entry\_mixed\_responsibility\_ratio}, \texttt{entry\_branch\_share}, and \texttt{entry\_effect\_share}. Measures entry functions retaining branching and effects instead of delegating. \\
Behavior monolith (\texttt{behavior\_monolith}) & Mean of standardized \texttt{largest\_function\_dominance}, \texttt{largest\_branch\_function\_dominance}, and \texttt{largest\_behavior\_function\_dominance}. Measures one function dominating source, branches, and visible behavior. \\
Control-state complexity (\texttt{control\_state\_burden}) & Mean of standardized $\log(1+\texttt{ccn\_p90})$, $\log(1+\texttt{argument\_count\_p90})$, and \texttt{mutable\_global\_state\_density\_per\_kloc}. Measures control-flow tail, interface width, and mutable global state. \\
Dependency topology (\texttt{dependency\_topology\_burden}) & Mean of standardized \texttt{dependency\_density}, \texttt{max\_module\_fanout\_ratio}, \texttt{cycle\_node\_ratio}, and \texttt{shared\_identifier\_ratio}. Measures dense dependencies and cross-file coupling. \\
Lexical complexity (\texttt{lexical\_complexity\_burden}) & Mean of standardized \texttt{mean\_line\_length}, \texttt{max\_line\_length}, \texttt{max\_brace\_depth}, and \texttt{duplicate\_line\_ratio}. Measures long, nested, and duplicated source. \\
Machine-command surface (\texttt{machine\_command\_count}) & Transformed standardized \texttt{machine\_command\_count}. Counts distinct command-level source locations that expose machine-readable output. \\
Effect-behavior locality (\texttt{effect\_behavior\_locality}) & Standardized \texttt{effect\_mixed\_logic\_ratio}. Captures the local recoverability of externally visible behavior decisions and effects. \\
\bottomrule
\end{tabularx}
\end{table}

\endgroup

\section{Repository Cases}
\label{app:repository-cases}

The evaluation uses the following 13 repository cases from ProgramBench
\citep{yang2026programbench}. Each paragraph names the repository, states its main
operation, and gives the difficulty label from the ProgramBench catalogue. Stage I and
the downstream tasks use these cases as fixed artifacts.

\paragraph{\texttt{alexpovel/srgn}.}
\texttt{srgn} performs syntax-aware search and replacement over source code in multiple
programming languages. Difficulty: 3.7 (Medium).

\paragraph{\texttt{bootandy/dust}.}
\texttt{dust} analyzes disk usage and presents directory sizes as a visual hierarchy.
Difficulty: 2.9 (Medium).

\paragraph{\texttt{canop/rhit}.}
\texttt{rhit} processes Nginx access logs and produces traffic summaries and statistics.
Difficulty: 2.8 (Medium).

\paragraph{\texttt{cweill/gotests}.}
\texttt{gotests} reads Go source declarations and generates test-function boilerplate from
their signatures. Difficulty: 2.5 (Medium).

\paragraph{\texttt{dundee/gdu}.}
\texttt{gdu} provides an interactive terminal interface for inspecting disk usage and
navigating directory-size summaries. Difficulty: 3.5 (Medium).

\paragraph{\texttt{guumaster/hostctl}.}
\texttt{hostctl} manages entries in \texttt{/etc/hosts} through named profiles and
command-line operations. Difficulty: 2.7 (Medium).

\paragraph{\texttt{hairyhenderson/gomplate}.}
\texttt{gomplate} renders templates from structured inputs and supports multiple external
data-source formats. Difficulty: 4.0 (Hard).

\paragraph{\texttt{isona/dirble}.}
\texttt{dirble} scans web targets to discover exposed directories and files. Difficulty:
3.0 (Medium).

\paragraph{\texttt{nachoparker/dutree}.}
\texttt{dutree} summarizes disk usage as a colored directory tree. Difficulty: 1.7
(Easy).

\paragraph{\texttt{naggie/dstask}.}
\texttt{dstask} is a Git-backed command-line manager for tasks and Markdown notes.
Difficulty: 3.0 (Medium).

\paragraph{\texttt{oppiliappan/statix}.}
\texttt{statix} analyzes Nix expressions and reports lint and diagnostic findings.
Difficulty: 3.0 (Medium).

\paragraph{\texttt{xampprocky/tokei}.}
\texttt{tokei} counts code, comment, and blank lines across programming languages.
Difficulty: 3.2 (Medium).

\paragraph{\texttt{yoav-lavi/melody}.}
\texttt{melody} compiles a readable pattern language into regular expressions. Difficulty:
3.0 (Medium).

\section{Model-Level Block Results}
\label{app:block-details}

\begingroup
\renewcommand{\texttt}[1]{%
  \ifmmode\mathtt{#1}%
  \else{\ttfamily\def\_{\char95\allowbreak}#1}%
  \fi}

\raggedbottom

This appendix reports the model-level view of every prespecified ablation block. Component rows
show producer-level means of the underlying static measurements, while association
rows show the corresponding artifact-level Partial $R^2$ for each downstream maintainer
profile, so that a block result can be traced back to the measurements that produce it. The
three principal blocks discussed in the paper appear first. The remaining blocks follow in
the same format.

Component columns contain artifact-level metrics averaged within each producer
model. Analysability and Reusability means cover 13 artifacts per producer. Testability
component means are computed once per unique Stage~I artifact represented by the 12 task instances.
For Testability, task outcomes for the same artifact are averaged before association rows
report artifact-level Partial $R^2$. Headers
use the same names as Table~\ref{tab:main-results}.

\begingroup
\setlength{\intextsep}{4pt}
\begin{table}[H]
\caption{Analysability: Lexical organization. The block represents lexical density,
cross-file naming, duplication, and local control structure. Each producer mean covers
13 artifacts.}
\label{tab:block-lexical-organization}
\centering
\scriptsize
\renewcommand{\arraystretch}{1.10}
\setlength{\tabcolsep}{2.2pt}
\textbf{Component values (A)}\\[1pt]
\begin{tabularx}{\columnwidth}{@{}p{1.28in}*{9}{>{\centering\arraybackslash}X}@{}}
\toprule
Component & DeepSeek V4 Flash & DeepSeek V4 Pro & GLM 5.1 & GLM 5.2 & HY3 & Kimi K2.7 Code & MiniMax M3 & GPT-5.6 Sol & Claude Opus 5 \\
\midrule
Comment lines (\%) & 1.56 & 3.30 & 2.97 & 3.79 & 6.02 & 1.46 & 5.21 & 2.35 & 2.25 \\
Functions/KLOC & 38.93 & 41.54 & 43.53 & 49.22 & 42.78 & 47.27 & 36.76 & 56.59 & 40.33 \\
Types/KLOC & 4.12 & 4.67 & 6.66 & 5.56 & 6.67 & 3.59 & 6.91 & 4.62 & 6.58 \\
Branches/KLOC & 276.07 & 230.07 & 288.74 & 243.59 & 250.75 & 242.35 & 225.59 & 414.54 & 201.65 \\
Imports/KLOC & 3.82 & 8.23 & 4.73 & 9.09 & 11.62 & 7.89 & 10.31 & 3.77 & 5.84 \\
\bottomrule
\end{tabularx}

\vspace{4pt}
\textbf{Component values (B)}\\[1pt]
\begin{tabularx}{\columnwidth}{@{}p{1.28in}*{9}{>{\centering\arraybackslash}X}@{}}
\toprule
Component & DeepSeek V4 Flash & DeepSeek V4 Pro & GLM 5.1 & GLM 5.2 & HY3 & Kimi K2.7 Code & MiniMax M3 & GPT-5.6 Sol & Claude Opus 5 \\
\midrule
Duplicate lines (\%) & 21.13 & 20.11 & 19.17 & 17.12 & 16.67 & 15.57 & 18.33 & 5.74 & 17.91 \\
Shared identifiers (\%) & 8.73 & 3.87 & 5.85 & 24.76 & 12.60 & 0.80 & 14.35 & 1.79 & 31.14 \\
Mean identifier span & 0.92 & 0.52 & 0.59 & 2.39 & 1.09 & 0.18 & 1.43 & 0.20 & 2.76 \\
Long lines (\%) & 0.84 & 1.40 & 1.82 & 3.93 & 1.07 & 2.24 & 1.21 & 5.96 & 0.76 \\
Maximum indent & 30.08 & 29.85 & 30.38 & 28.62 & 27.08 & 30.38 & 31.31 & 24.38 & 33.92 \\
\bottomrule
\end{tabularx}

\vspace{4pt}
\textbf{Block result}\\[1pt]
\begin{tabularx}{\columnwidth}{@{}X*{2}{>{\centering\arraybackslash}p{1.0in}}@{}}
\toprule
Outcome & Profile & Partial $R^2$ \\
\midrule
Analysability score & DeepSeek V4 Flash & 13.80\% \\
Analysability score & HY3 & 16.00\% \\
Analysability score & Kimi K2.7 Code & 23.28\% \\
\bottomrule
\end{tabularx}

\vspace{2pt}
\begin{minipage}{\columnwidth}
\footnotesize
The regression applies $\log(1+x)$ to maximum indent and standardizes all 10 components over
the complete 117-artifact Stage I panel. Each profile-specific model uses the resulting 104
non-diagonal observations. Partial $R^2$ is conditional on case, producer model, and language.
\end{minipage}
\end{table}

\begin{table}[H]
\caption{Reusability: Observable contract path. The block represents how directly a
public command reaches an observable result, including direct output and named-helper paths. Each producer mean
covers 13 artifacts.}
\label{tab:block-observable-contract-path}
\centering
\scriptsize
\renewcommand{\arraystretch}{1.10}
\setlength{\tabcolsep}{2.2pt}
\textbf{Component values}\\[1pt]
\begin{tabularx}{\columnwidth}{@{}p{1.28in}*{9}{>{\centering\arraybackslash}X}@{}}
\toprule
Component & DeepSeek V4 Flash & DeepSeek V4 Pro & GLM 5.1 & GLM 5.2 & HY3 & Kimi K2.7 Code & MiniMax M3 & GPT-5.6 Sol & Claude Opus 5 \\
\midrule
Direct output (\%) & 28.38 & 44.33 & 58.32 & 46.25 & 48.72 & 48.38 & 36.93 & 51.24 & 47.66 \\
Renderer coverage (\%) & 57.29 & 37.19 & 40.54 & 47.44 & 63.78 & 33.33 & 70.81 & 61.54 & 24.58 \\
Branch-to-output distance & 0.887 & 0.985 & 1.064 & 1.521 & 1.049 & 0.967 & 1.280 & 0.912 & 2.177 \\
Observable-path functions (\%) & 32.32 & 33.84 & 26.28 & 18.61 & 32.00 & 22.93 & 25.25 & 27.81 & 23.74 \\
\bottomrule
\end{tabularx}

\vspace{4pt}
\textbf{Block result}\\[1pt]
\begin{tabularx}{\columnwidth}{@{}X*{3}{>{\centering\arraybackslash}p{.82in}}@{}}
\toprule
Outcome & Profile & Partial $R^2$ \\
\midrule
Construction tokens & DeepSeek V4 Flash & 13.00\% \\
Construction tokens & HY3 & 12.84\% \\
Construction tokens & Kimi K2.7 Code & 4.09\% \\
Source reuse share & DeepSeek V4 Flash & 8.01\% \\
Source reuse share & HY3 & 5.53\% \\
Source reuse share & Kimi K2.7 Code & 11.86\% \\
\bottomrule
\end{tabularx}

\vspace{2pt}
\begin{minipage}{\columnwidth}
\footnotesize
Direct output is the share of public commands that emit an observable result without an
intervening named helper. Branch-to-output distance is the mean number of branch levels
between a command entry and the statement producing its result. All four components are
standardized over the complete 117-artifact Stage I panel. Each profile-specific model uses
the resulting 104 non-diagonal observations. Results control for case, producer model,
implementation language, and log source size.
\end{minipage}
\end{table}

\begin{table}[H]
\caption{Testability: Behavior localization. The block combines source-layout
recoverability with the concentration of source, branches, and externally visible
behavior in dominant functions. Component values are producer-level means, with source
features extracted once per unique Stage~I artifact.}
\label{tab:block-behavior-localization}
\centering
\scriptsize
\renewcommand{\arraystretch}{1.10}
\setlength{\tabcolsep}{2.2pt}
\textbf{Layout components}\\[1pt]
\begin{tabularx}{\columnwidth}{@{}p{1.22in}*{9}{>{\centering\arraybackslash}X}@{}}
\toprule
Component & DeepSeek V4 Flash & DeepSeek V4 Pro & GLM 5.1 & GLM 5.2 & HY3 & Kimi K2.7 Code & MiniMax M3 & GPT-5.6 Sol & Claude Opus 5 \\
\midrule
Root source (\%) & 71.4 & 71.4 & 57.1 & 42.9 & 42.9 & 85.7 & 24.5 & 100.0 & 28.6 \\
Maximum depth & 0.29 & 0.29 & 0.57 & 0.57 & 0.71 & 0.14 & 1.00 & 0.00 & 0.71 \\
Largest file (\%) & 82.5 & 95.5 & 100.0 & 49.4 & 78.7 & 100.0 & 79.0 & 100.0 & 42.5 \\
Top 3 files (\%) & 95.6 & 99.2 & 100.0 & 72.5 & 89.7 & 100.0 & 88.8 & 100.0 & 68.9 \\
Layout score & 0.51 & $-0.02$ & 0.06 & $-0.39$ & 0.19 & $-0.19$ & 0.42 & $-0.12$ & $-0.45$ \\
\bottomrule
\end{tabularx}

\vspace{4pt}
\textbf{Behavior components}\\[1pt]
\begin{tabularx}{\columnwidth}{@{}p{1.22in}*{9}{>{\centering\arraybackslash}X}@{}}
\toprule
Component & DeepSeek V4 Flash & DeepSeek V4 Pro & GLM 5.1 & GLM 5.2 & HY3 & Kimi K2.7 Code & MiniMax M3 & GPT-5.6 Sol & Claude Opus 5 \\
\midrule
Largest function (\%) & 16.6 & 5.5 & 7.2 & 3.7 & 9.7 & 7.8 & 7.3 & 15.2 & 9.5 \\
Largest branch function (\%) & 17.2 & 4.4 & 12.2 & 7.0 & 13.7 & 4.0 & 10.4 & 16.7 & 10.5 \\
Largest behavior function (\%) & 17.3 & 9.7 & 12.0 & 6.1 & 11.9 & 5.7 & 8.9 & 15.7 & 10.6 \\
Monolith score & 0.67 & $-0.36$ & 0.01 & $-0.46$ & 0.14 & $-0.41$ & $-0.14$ & 0.55 & $0.00$ \\
Localization score & 0.08 & $-0.17$ & $-0.03$ & $-0.04$ & $-0.02$ & $-0.11$ & $-0.28$ & 0.34 & 0.22 \\
\bottomrule
\end{tabularx}

\vspace{4pt}
\textbf{Block result}\\[1pt]
\begin{tabularx}{\columnwidth}{@{}X*{4}{>{\centering\arraybackslash}p{.78in}}@{}}
\toprule
Outcome & Profile & Signed $r$ & Partial $R^2$ \\
\midrule
Construction tokens & DeepSeek V4 Flash & 0.228 & 5.18\% \\
Construction tokens & HY3 & 0.235 & 5.50\% \\
Construction tokens & Kimi K2.7 Code & $-0.035$ & 0.12\% \\
\bottomrule
\end{tabularx}

\vspace{2pt}
\begin{minipage}{\columnwidth}
\footnotesize
The layout score contrasts visible internal layering with dominant-file concentration.
The monolith score averages the three standardized dominance measures. The behavior-localization
score is $(\text{monolith}-\text{layout})/2$, so higher values represent behavior that is
harder to locate and more concentrated in dominant functions. The 96 non-diagonal task runs
are first averaged within artifact before fitting the artifact-level model, which controls for
case, producer model, language, and within-case Stage I pass rate.
\end{minipage}
\end{table}

\endgroup

\input{appendix_block_tables.tex}

\endgroup

\section{Concrete Downstream Task Examples}
\label{app:task-examples}

This appendix gives one complete downstream task instance for each of the three maintenance demands. Each
example states the repository context, the request supplied to the agent, the required
processing steps, and the resulting interface. The examples use the same task contracts
as the evaluation runs.

\subsection{Analysability: Melody Pattern Compilation and Validation}
\label{app:example-analysability}

\paragraph{Background.}
\texttt{yoav-lavi/melody} provides a readable pattern language that is compiled into
regular expressions and then used to match strings. The task examines the observable
relationship between a pattern, its compiled expression, and a collection of samples.

\paragraph{Request.}
The input contains an ordered array of policy rows. Each row has an identifier
\texttt{id}, a Melody pattern \texttt{pattern}, and an array of string \texttt{samples}.
Patterns may contain literal route text, pattern operators, and wildcard constructs.
Samples include strings that match the pattern and strings that do not.

\paragraph{Processing.}
For each policy, the executable first compiles the Melody pattern. Every sample is then
tested against the same compiled pattern. The policy order and sample order are retained.
Compilation output is normalized by removing its trailing line ending. A compilation
failure or a sample-evaluation error terminates the request with a failure status.

\paragraph{Output.}
The response contains the policies in input order. Each policy contains its identifier,
compiled regular expression, and sample results. A sample result contains the original
sample string and a Boolean \texttt{matched} field. The response also contains
\texttt{all\_compiled}, which is true when every policy has been compiled successfully.

\subsection{Reusability: Rhit Incident-Triage Consumer}
\label{app:example-reusability}

\paragraph{Background.}
\texttt{canop/rhit} reads Nginx access logs and provides filtering and projection
operations over the recorded requests. The downstream task packages these operations in
a JSON interface for incident triage.

\paragraph{Request.}
The consumer receives one JSON object containing a log path and an ordered array of
queries. A query selects records by HTTP status or request method and has the form
\texttt{\{kind, value\}}, where \texttt{kind} is \texttt{status} or \texttt{method}.

\paragraph{Processing.}
Each query is executed independently through the existing Rhit executable. Selected
records are normalized to string \texttt{method}, string \texttt{path}, string
\texttt{status}, and integer \texttt{bytes\_sent}. Records returned by multiple queries
are merged and duplicate rows are removed. The merged records are sorted by path, method,
and status. The consumer then counts the records and checks whether any selected status
belongs to the HTTP 5xx class.

\paragraph{Output.}
The success response contains exactly \texttt{incidents}, \texttt{incident\_count}, and
\texttt{has\_server\_error}. \texttt{incidents} is the normalized, deduplicated, sorted
record array. \texttt{incident\_count} is its length, and \texttt{has\_server\_error}
is a Boolean derived from the selected status values. The consumer reads one JSON document
from standard input, writes one JSON document to standard output, and returns a non-zero
status for malformed or schema-invalid input.

\subsection{Testability: Tokei Streaming and Filtering Tester}
\label{app:example-testability}

\paragraph{Background.}
\texttt{xampprocky/tokei} counts code, comment, and blank lines by programming language.
Its command-line interface exposes both a line-oriented streaming JSON surface and a
document-oriented report surface. File visibility, filtering, and symbolic-link handling
are part of the observable behavior.

\paragraph{Fixture and scenarios.}
The tester creates a fresh fixture containing files from multiple languages, an empty
file, hidden files, ignore files, an excludeable directory, a Markdown file, and a
symbolic link. Seven scenarios run against this fixture: full streaming output, full
report output, ignore-rule comparison, exclude-pattern filtering, language allow-list
filtering, symbolic-link handling, and the corresponding output-surface comparisons.

\paragraph{Processing.}
For every scenario, the tester invokes the supplied executable with the specified
arguments and captures stdout, stderr, and the process exit code. Streaming output is
parsed line by line. Report output is parsed as one JSON document. File records are
normalized to relative paths and retain language, blank-line, code-line, and comment-line
counts. Language-level file counts and totals are derived from the normalized records.
The tester computes path and statistic differences introduced by ignore rules, exclude
patterns, language filters, and the two output surfaces.

\paragraph{Output.}
The result records the scenario order and, for every scenario, its process outcome,
parsed records, language totals, report language keys, and parse-error count. Relation
fields contain the ordered path sets and statistic differences for the declared scenario
pairs. The tester emits one JSON result document after all seven scenarios have been
processed.
\end{document}

%% file: math_commands.tex
\usepackage{amsmath,amsfonts,bm}

\def\eqref#1{equation~\ref{#1}}
\def\1{\bm{1}}

\DeclareMathAlphabet{\mathsfit}{\encodingdefault}{\sfdefault}{m}{sl}
\SetMathAlphabet{\mathsfit}{bold}{\encodingdefault}{\sfdefault}{bx}{n}

%% file: appendix_summary_results.tex
\clearpage
\section{Supplementary Summary Results}
\label{app:summary-results}

\subsection{Producer-Level Outcomes and Rank Comparisons}
\label{app:summary-outcomes}

\begin{figure}[htb]
\centering
\begin{tikzpicture}[font=\scriptsize,x=0.995cm]
  \node[anchor=south,font=\scriptsize\bfseries] at (1.05,-0.16) {Analysability};
  \node[anchor=north,font=\tiny,gray!50!black] at (1.05,-3.18) {$\bar\tau_a=+0.07$};
  \node[anchor=north,font=\tiny] at (0.00,-2.62) {\shortstack{DeepSeek V4\\Flash}};
  \node[anchor=north,font=\tiny] at (1.05,-2.62) {HY3};
  \node[anchor=north,font=\tiny] at (2.10,-2.62) {\shortstack{Kimi K2.7\\Code}};
  \node[anchor=east,font=\tiny,gray] at (-0.28,-0.42) {1};
  \node[anchor=east,font=\tiny,gray] at (-0.28,-0.84) {2};
  \node[anchor=east,font=\tiny,gray] at (-0.28,-1.26) {3};
  \node[anchor=east,font=\tiny,gray] at (-0.28,-1.68) {4};
  \node[anchor=east,font=\tiny,gray] at (-0.28,-2.10) {5};
  \node[anchor=east,font=\tiny,gray] at (-0.28,-2.52) {6};
  \draw[blue!60!black,line width=.8pt,opacity=.85] (0.00,-2.52) -- (1.05,-0.84) -- (2.10,-1.26);
  \fill[blue!60!black] (0.00,-2.52) circle (1.6pt);
  \fill[blue!60!black] (1.05,-0.84) circle (1.6pt);
  \fill[blue!60!black] (2.10,-1.26) circle (1.6pt);
  \draw[orange!85!black,line width=.8pt,opacity=.85] (0.00,-2.10) -- (1.05,-2.52) -- (2.10,-0.42);
  \fill[orange!85!black] (0.00,-2.10) circle (1.6pt);
  \fill[orange!85!black] (1.05,-2.52) circle (1.6pt);
  \fill[orange!85!black] (2.10,-0.42) circle (1.6pt);
  \draw[teal!65!black,line width=.8pt,opacity=.85] (-0.025,-1.05) -- (1.05,-1.26) -- (2.10,-0.84);
  \fill[teal!65!black] (-0.025,-1.05) circle (1.6pt);
  \fill[teal!65!black] (1.05,-1.26) circle (1.6pt);
  \fill[teal!65!black] (2.10,-0.84) circle (1.6pt);
  \draw[violet!70!black,line width=.8pt,opacity=.85] (0.025,-1.05) -- (1.05,-1.68) -- (2.10,-2.10);
  \fill[violet!70!black] (0.025,-1.05) circle (1.6pt);
  \fill[violet!70!black] (1.05,-1.68) circle (1.6pt);
  \fill[violet!70!black] (2.10,-2.10) circle (1.6pt);
  \draw[red!65!black,line width=.8pt,opacity=.85] (0.00,-0.42) -- (1.05,-0.42) -- (2.10,-1.68);
  \fill[red!65!black] (0.00,-0.42) circle (1.6pt);
  \fill[red!65!black] (1.05,-0.42) circle (1.6pt);
  \fill[red!65!black] (2.10,-1.68) circle (1.6pt);
  \draw[black!55,line width=.8pt,opacity=.85] (0.00,-1.68) -- (1.05,-2.10) -- (2.10,-2.52);
  \fill[black!55] (0.00,-1.68) circle (1.6pt);
  \fill[black!55] (1.05,-2.10) circle (1.6pt);
  \fill[black!55] (2.10,-2.52) circle (1.6pt);
  \node[anchor=south,font=\scriptsize\bfseries] at (4.60,-0.16) {Reuse share};
  \node[anchor=north,font=\tiny,gray!50!black] at (4.60,-3.18) {$\bar\tau_a=+0.47$};
  \node[anchor=north,font=\tiny] at (3.55,-2.62) {\shortstack{DeepSeek V4\\Flash}};
  \node[anchor=north,font=\tiny] at (4.60,-2.62) {HY3};
  \node[anchor=north,font=\tiny] at (5.65,-2.62) {\shortstack{Kimi K2.7\\Code}};
  \draw[blue!60!black,line width=.8pt,opacity=.85] (3.55,-2.52) -- (4.60,-1.26) -- (5.65,-2.10);
  \fill[blue!60!black] (3.55,-2.52) circle (1.6pt);
  \fill[blue!60!black] (4.60,-1.26) circle (1.6pt);
  \fill[blue!60!black] (5.65,-2.10) circle (1.6pt);
  \draw[orange!85!black,line width=.8pt,opacity=.85] (3.55,-1.26) -- (4.60,-2.52) -- (5.65,-1.68);
  \fill[orange!85!black] (3.55,-1.26) circle (1.6pt);
  \fill[orange!85!black] (4.60,-2.52) circle (1.6pt);
  \fill[orange!85!black] (5.65,-1.68) circle (1.6pt);
  \draw[teal!65!black,line width=.8pt,opacity=.85] (3.55,-1.68) -- (4.60,-1.68) -- (5.65,-1.26);
  \fill[teal!65!black] (3.55,-1.68) circle (1.6pt);
  \fill[teal!65!black] (4.60,-1.68) circle (1.6pt);
  \fill[teal!65!black] (5.65,-1.26) circle (1.6pt);
  \draw[violet!70!black,line width=.8pt,opacity=.85] (3.55,-0.42) -- (4.60,-0.84) -- (5.65,-0.42);
  \fill[violet!70!black] (3.55,-0.42) circle (1.6pt);
  \fill[violet!70!black] (4.60,-0.84) circle (1.6pt);
  \fill[violet!70!black] (5.65,-0.42) circle (1.6pt);
  \draw[red!65!black,line width=.8pt,opacity=.85] (3.55,-2.10) -- (4.60,-2.10) -- (5.65,-2.52);
  \fill[red!65!black] (3.55,-2.10) circle (1.6pt);
  \fill[red!65!black] (4.60,-2.10) circle (1.6pt);
  \fill[red!65!black] (5.65,-2.52) circle (1.6pt);
  \draw[black!55,line width=.8pt,opacity=.85] (3.55,-0.84) -- (4.60,-0.42) -- (5.65,-0.84);
  \fill[black!55] (3.55,-0.84) circle (1.6pt);
  \fill[black!55] (4.60,-0.42) circle (1.6pt);
  \fill[black!55] (5.65,-0.84) circle (1.6pt);
  \node[anchor=south,font=\scriptsize\bfseries] at (8.15,-0.16) {Reuse tokens};
  \node[anchor=north,font=\tiny,gray!50!black] at (8.15,-3.18) {$\bar\tau_a=+0.47$};
  \node[anchor=north,font=\tiny] at (7.10,-2.62) {\shortstack{DeepSeek V4\\Flash}};
  \node[anchor=north,font=\tiny] at (8.15,-2.62) {HY3};
  \node[anchor=north,font=\tiny] at (9.20,-2.62) {\shortstack{Kimi K2.7\\Code}};
  \draw[blue!60!black,line width=.8pt,opacity=.85] (7.10,-1.26) -- (8.15,-0.84) -- (9.20,-0.42);
  \fill[blue!60!black] (7.10,-1.26) circle (1.6pt);
  \fill[blue!60!black] (8.15,-0.84) circle (1.6pt);
  \fill[blue!60!black] (9.20,-0.42) circle (1.6pt);
  \draw[orange!85!black,line width=.8pt,opacity=.85] (7.10,-0.84) -- (8.15,-1.68) -- (9.20,-1.26);
  \fill[orange!85!black] (7.10,-0.84) circle (1.6pt);
  \fill[orange!85!black] (8.15,-1.68) circle (1.6pt);
  \fill[orange!85!black] (9.20,-1.26) circle (1.6pt);
  \draw[teal!65!black,line width=.8pt,opacity=.85] (7.10,-2.10) -- (8.15,-2.10) -- (9.20,-1.68);
  \fill[teal!65!black] (7.10,-2.10) circle (1.6pt);
  \fill[teal!65!black] (8.15,-2.10) circle (1.6pt);
  \fill[teal!65!black] (9.20,-1.68) circle (1.6pt);
  \draw[violet!70!black,line width=.8pt,opacity=.85] (7.10,-1.68) -- (8.15,-0.42) -- (9.20,-2.10);
  \fill[violet!70!black] (7.10,-1.68) circle (1.6pt);
  \fill[violet!70!black] (8.15,-0.42) circle (1.6pt);
  \fill[violet!70!black] (9.20,-2.10) circle (1.6pt);
  \draw[red!65!black,line width=.8pt,opacity=.85] (7.10,-0.42) -- (8.15,-1.26) -- (9.20,-0.84);
  \fill[red!65!black] (7.10,-0.42) circle (1.6pt);
  \fill[red!65!black] (8.15,-1.26) circle (1.6pt);
  \fill[red!65!black] (9.20,-0.84) circle (1.6pt);
  \draw[black!55,line width=.8pt,opacity=.85] (7.10,-2.52) -- (8.15,-2.52) -- (9.20,-2.52);
  \fill[black!55] (7.10,-2.52) circle (1.6pt);
  \fill[black!55] (8.15,-2.52) circle (1.6pt);
  \fill[black!55] (9.20,-2.52) circle (1.6pt);
  \node[anchor=south,font=\scriptsize\bfseries] at (11.70,-0.16) {Test tokens};
  \node[anchor=north,font=\tiny,gray!50!black] at (11.70,-3.18) {$\bar\tau_a=-0.07$};
  \node[anchor=north,font=\tiny] at (10.65,-2.62) {\shortstack{DeepSeek V4\\Flash}};
  \node[anchor=north,font=\tiny] at (11.70,-2.62) {HY3};
  \node[anchor=north,font=\tiny] at (12.75,-2.62) {\shortstack{Kimi K2.7\\Code}};
  \draw[blue!60!black,line width=.8pt,opacity=.85] (10.65,-1.68) -- (11.70,-1.68) -- (12.75,-1.26);
  \fill[blue!60!black] (10.65,-1.68) circle (1.6pt);
  \fill[blue!60!black] (11.70,-1.68) circle (1.6pt);
  \fill[blue!60!black] (12.75,-1.26) circle (1.6pt);
  \draw[orange!85!black,line width=.8pt,opacity=.85] (10.65,-2.10) -- (11.70,-1.26) -- (12.75,-2.52);
  \fill[orange!85!black] (10.65,-2.10) circle (1.6pt);
  \fill[orange!85!black] (11.70,-1.26) circle (1.6pt);
  \fill[orange!85!black] (12.75,-2.52) circle (1.6pt);
  \draw[teal!65!black,line width=.8pt,opacity=.85] (10.65,-2.52) -- (11.70,-0.42) -- (12.75,-0.42);
  \fill[teal!65!black] (10.65,-2.52) circle (1.6pt);
  \fill[teal!65!black] (11.70,-0.42) circle (1.6pt);
  \fill[teal!65!black] (12.75,-0.42) circle (1.6pt);
  \draw[violet!70!black,line width=.8pt,opacity=.85] (10.65,-0.84) -- (11.70,-0.84) -- (12.75,-0.84);
  \fill[violet!70!black] (10.65,-0.84) circle (1.6pt);
  \fill[violet!70!black] (11.70,-0.84) circle (1.6pt);
  \fill[violet!70!black] (12.75,-0.84) circle (1.6pt);
  \draw[red!65!black,line width=.8pt,opacity=.85] (10.65,-1.26) -- (11.70,-2.10) -- (12.75,-2.10);
  \fill[red!65!black] (10.65,-1.26) circle (1.6pt);
  \fill[red!65!black] (11.70,-2.10) circle (1.6pt);
  \fill[red!65!black] (12.75,-2.10) circle (1.6pt);
  \draw[black!55,line width=.8pt,opacity=.85] (10.65,-0.42) -- (11.70,-2.52) -- (12.75,-1.68);
  \fill[black!55] (10.65,-0.42) circle (1.6pt);
  \fill[black!55] (11.70,-2.52) circle (1.6pt);
  \fill[black!55] (12.75,-1.68) circle (1.6pt);
  \draw[blue!60!black,line width=.8pt] (0.10,-3.82) -- (0.42,-3.82);
  \fill[blue!60!black] (0.26,-3.82) circle (1.6pt);
  \node[anchor=west,font=\tiny] at (0.48,-3.82) {DeepSeek V4 Pro};
  \draw[orange!85!black,line width=.8pt] (2.22,-3.82) -- (2.54,-3.82);
  \fill[orange!85!black] (2.38,-3.82) circle (1.6pt);
  \node[anchor=west,font=\tiny] at (2.60,-3.82) {GLM 5.1};
  \draw[teal!65!black,line width=.8pt] (4.35,-3.82) -- (4.67,-3.82);
  \fill[teal!65!black] (4.51,-3.82) circle (1.6pt);
  \node[anchor=west,font=\tiny] at (4.73,-3.82) {GLM 5.2};
  \draw[violet!70!black,line width=.8pt] (6.47,-3.82) -- (6.79,-3.82);
  \fill[violet!70!black] (6.63,-3.82) circle (1.6pt);
  \node[anchor=west,font=\tiny] at (6.85,-3.82) {MiniMax M3};
  \draw[red!65!black,line width=.8pt] (8.60,-3.82) -- (8.92,-3.82);
  \fill[red!65!black] (8.76,-3.82) circle (1.6pt);
  \node[anchor=west,font=\tiny] at (8.98,-3.82) {GPT-5.6 Sol};
  \draw[black!55,line width=.8pt] (10.72,-3.82) -- (11.04,-3.82);
  \fill[black!55] (10.88,-3.82) circle (1.6pt);
  \node[anchor=west,font=\tiny] at (11.10,-3.82) {Claude Opus 5};
\end{tikzpicture}
\caption{Producer rank under each downstream outcome, as the fixed maintainer profile
changes. Ranks run from 1 (best) to 6, with average ranks for exact ties, and cover the six producers evaluated under all three
profiles. The other three, which each serve as a maintainer, are excluded from this restricted view. A path
that stays level is an ordering that transfers between maintainers, and $\bar\tau_a$ is the
mean Kendall $\tau_a$ over the three profile pairs for these six producers. The two
Reusability panels agree the most ($\bar\tau_a=+0.47$, with 12 of the 45 producer pairs
changing order) and the Testability panel the least ($-0.07$, 24 of 45). Crossings remain
common even where the coefficient is positive. Section~\ref{sec:task-results} reports the same quantity over the seven
producers common to each profile pair. The four panels order the producers differently from
one another, as summarized in Finding~1.}
\label{fig:rank-transfer}
\end{figure}
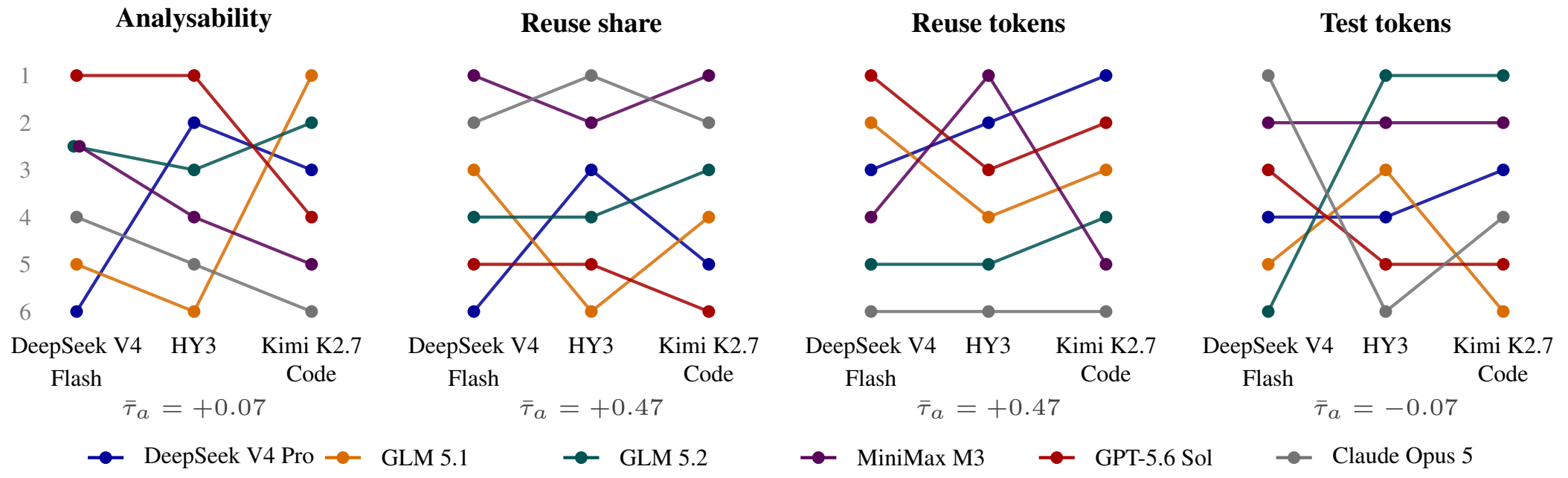

Table~\ref{tab:main-results} retains the complete producer-level outcomes underlying
Figure~\ref{fig:outcome-profiles}, including the upstream correctness reference and static
Modularity proxy. Figure~\ref{fig:rank-transfer} shows the restricted set of six producers
observed under all three maintainer profiles. Its coefficients use a different producer
intersection from the pairwise comparisons in Section~\ref{sec:task-results}.

\begin{table}[htb]
\caption{Producer-level outcomes under each maintainer. A dash marks the producer that
is that row's maintainer, and that cell is not evaluated. Construction tokens are multiples of the row median
(Reusability 859k, 659k, 1{,}343k, and Testability 292k, 243k, 160k). Bold and underline mark the
best and second best. The mean skips missing cells. $\dagger$ marks a mean over two profiles,
where the third profile has no cell. Rank statistics use unrounded producer-level values and
retain exact ties.}
\label{tab:main-results}
\centering
\scriptsize
\setlength{\tabcolsep}{1.7pt}
\renewcommand{\arraystretch}{1.02}
\begin{tabularx}{\textwidth}{@{}p{1.62in}*{9}{>{\centering\arraybackslash}X}@{}}
\toprule
 & DeepSeek V4 Flash & DeepSeek V4 Pro & GLM 5.1 & GLM 5.2 & HY3 & Kimi K2.7 Code & MiniMax M3 & GPT-5.6 Sol & Claude Opus 5 \\
\midrule
\multicolumn{10}{@{}l}{\textit{Analysability score (\%), higher better}} \\[1pt]
\quad under DeepSeek V4 Flash & -- & 86.8 & 86.9 & 89.2 & \underline{91.9} & 89.7 & 89.2 & \textbf{96.3} & 87.2 \\
\quad under HY3 & 90.9 & \underline{91.7} & 86.3 & 86.9 & -- & \textbf{92.6} & 86.8 & \textbf{92.6} & 86.5 \\
\quad under Kimi K2.7 Code & 91.1 & 91.9 & \textbf{92.2} & \underline{92.0} & 88.2 & -- & 86.8 & 91.7 & 85.7 \\
\quad \textit{mean of the above} & 91.0$^{\dagger}$ & 90.1 & 88.5 & 89.4 & 90.0$^{\dagger}$ & \underline{91.2}$^{\dagger}$ & 87.6 & \textbf{93.5} & 86.5 \\
\addlinespace[3pt]
\multicolumn{10}{@{}l}{\textit{Reusability source reuse share (\%), higher better}} \\[1pt]
\quad under DeepSeek V4 Flash & -- & 76.7 & 78.8 & 78.3 & 78.6 & \underline{80.5} & \textbf{82.2} & 77.8 & 80.0 \\
\quad under HY3 & 74.7 & 80.2 & 71.4 & 79.1 & -- & 79.9 & \underline{80.5} & 75.9 & \textbf{85.5} \\
\quad under Kimi K2.7 Code & 72.2 & 76.6 & 76.9 & 79.8 & 77.7 & -- & \textbf{84.6} & 72.5 & \underline{82.1} \\
\quad \textit{mean of the above} & 73.5$^{\dagger}$ & 77.8 & 75.7 & 79.1 & 78.2$^{\dagger}$ & 80.2$^{\dagger}$ & \underline{82.4} & 75.4 & \textbf{82.5} \\
\addlinespace[3pt]
\multicolumn{10}{@{}l}{\textit{Reusability construction tokens, $\times$ profile median, lower better}} \\[1pt]
\quad under DeepSeek V4 Flash & -- & 0.93 & \underline{0.87} & 1.50 & 0.90 & 1.07 & 1.21 & \textbf{0.69} & 1.54 \\
\quad under HY3 & 1.30 & \underline{0.83} & 1.00 & 1.32 & -- & 1.00 & \textbf{0.82} & 0.95 & 1.61 \\
\quad under Kimi K2.7 Code & 1.15 & \underline{0.80} & 0.90 & 1.10 & \textbf{0.65} & -- & 1.15 & 0.88 & 1.47 \\
\quad \textit{mean of the above} & 1.23$^{\dagger}$ & 0.86 & 0.93 & 1.30 & \textbf{0.78}$^{\dagger}$ & 1.03$^{\dagger}$ & 1.06 & \underline{0.84} & 1.54 \\
\addlinespace[3pt]
\multicolumn{10}{@{}l}{\textit{Testability construction tokens, $\times$ profile median, lower better}} \\[1pt]
\quad under DeepSeek V4 Flash & -- & 0.92 & 1.08 & 1.20 & 1.11 & 1.21 & \underline{0.91} & \underline{0.91} & \textbf{0.77} \\
\quad under HY3 & 1.07 & 0.93 & 0.87 & \textbf{0.60} & -- & 1.09 & \underline{0.70} & 1.14 & 1.22 \\
\quad under Kimi K2.7 Code & \textbf{0.68} & 0.98 & 1.24 & \underline{0.92} & 1.24 & -- & 0.93 & 1.11 & 1.02 \\
\quad \textit{mean of the above} & \underline{0.87}$^{\dagger}$ & 0.94 & 1.06 & 0.91 & 1.17$^{\dagger}$ & 1.15$^{\dagger}$ & \textbf{0.85} & 1.05 & 1.00 \\
\addlinespace[3pt]
\midrule
\multicolumn{10}{@{}l}{\textit{Measured once per artifact, independent of maintainer}} \\[1pt]
\quad Modularity LCOM$_{\mathrm{HS}}$, lower better & 0.494 & 0.468 & 0.586 & 0.628 & 0.470 & \textbf{0.409} & 0.674 & \underline{0.428} & 0.596 \\
\quad Stage I pass rate (\%) & 51.8 & 55.5 & 56.4 & 70.4 & 45.3 & 58.8 & 55.7 & \underline{70.6} & \textbf{86.2} \\
\bottomrule
\end{tabularx}
\end{table}

\begin{table}[htb]
\caption{Pairwise Kendall $\tau_a$ over the seven producers shared by each maintainer pair.}
\label{tab:pairwise-rank-transfer}
\centering
\small
\setlength{\tabcolsep}{7pt}
\begin{tabular}{@{}lrrrr@{}}
\toprule
\textbf{Outcome} & \textbf{Flash--HY3} & \textbf{Flash--Kimi} & \textbf{HY3--Kimi} & \textbf{Mean} \\
\midrule
Analysability & $+0.52$ & $-0.10$ & $+0.05$ & $+0.16$ \\
Reuse share & $+0.24$ & $+0.62$ & $+0.52$ & $+0.46$ \\
Reuse tokens & $+0.43$ & $+0.52$ & $+0.52$ & $+0.49$ \\
Test tokens & $-0.33$ & $+0.05$ & $+0.24$ & $-0.02$ \\
\bottomrule
\end{tabular}
\end{table}

\Needspace{25\baselineskip}
\subsection{Source-Feature Association Summary}
\label{app:summary-features}

Table~\ref{tab:feature-signals} gives the exact values visualized in
Figure~\ref{fig:source-feature-signals}. These are conditional associations, not estimates
of the effect of editing the source. The behavioral-localization association under Kimi K2.7 Code
has signed $r=-0.035$. A small fitted association or a non-significant test is not evidence
that the underlying association is exactly zero. The block catalogue and full candidate
family results remain in Appendices~\ref{app:block-catalogue} and~\ref{app:block-details}.

\begin{table}[H]
\caption{Ablation study: principal prespecified feature blocks for the three maintenance demands, evaluated under DeepSeek V4 Flash, HY3, and Kimi K2.7 Code. Partial $R^2$ is the residual variation the block accounts for conditional on the outcome-specific controls. $q$ is the within-outcome Benjamini--Hochberg value.}
\label{tab:feature-signals}
\centering
\scriptsize
\setlength{\tabcolsep}{2.5pt}
\renewcommand{\tabularxcolumn}[1]{m{#1}}
\begin{tabularx}{\columnwidth}{@{}>{\raggedright\arraybackslash}m{.65in}>{\raggedright\arraybackslash}m{.65in}>{\raggedright\arraybackslash}X>{\centering\arraybackslash}m{.30in}>{\centering\arraybackslash}m{.30in}>{\centering\arraybackslash}m{.30in}>{\centering\arraybackslash}m{.30in}>{\centering\arraybackslash}m{.30in}>{\centering\arraybackslash}m{.30in}@{}}
\toprule
Demand & Outcome & Feature block and meaning & \multicolumn{2}{c}{\shortstack{DeepSeek V4\\Flash}} & \multicolumn{2}{c}{HY3} & \multicolumn{2}{c}{\shortstack{Kimi K2.7\\Code}} \\
\cmidrule(lr){4-5}\cmidrule(lr){6-7}\cmidrule(l){8-9}
 & & & \shortstack{Partial\\$R^2$} & $q$ & \shortstack{Partial\\$R^2$} & $q$ & \shortstack{Partial\\$R^2$} & $q$ \\
\midrule
Analysability & \shortstack[l]{Analysability\\score} & Lexical organization: density, cross-file spread, duplication, and local control & 13.80\% & 0.0031 & 16.00\% & 0.0157 & 23.28\% & 0.0198 \\
\midrule
Reusability & \shortstack[l]{Construction\\tokens} & Observable contract path: distance from public entry to an observable result & 13.00\% & 0.0108 & 12.84\% & 0.0084 & 4.09\% & 0.0753 \\
Reusability & \shortstack[l]{Source reuse\\share} & Observable contract path: distance from public entry to an observable result & 8.01\% & 0.0095 & 5.53\% & 0.0588 & 11.86\% & 0.0098 \\
\midrule
Testability & \shortstack[l]{Construction\\tokens} & Behavior localization: layout opacity and behavior concentrated in dominant functions & 5.18\% & 0.0406 & 5.50\% & 0.0210 & 0.12\% & 0.8082 \\
\bottomrule
\end{tabularx}
\end{table}

\Needspace{16\baselineskip}
\subsection{Additional Cohesion Analysis}
\label{app:additional-cohesion}

Within eligible artifacts, the mean number of methods per stateful unit accounts for
22.17\% of residual LCOM\textsubscript{HS} variation ($p=0.0013$, $q=0.0052$,
leave-one-case-out $r=0.321$--$0.542$), conditional on case, producer-model, and language
controls. Broader method sets are associated with less field sharing. This association
concerns a structural quantity that also enters the definition of LCOM\textsubscript{HS}.
It does not establish the downstream effect of cohesion.

Three pairs of artifacts produced for the same case have reversed static and downstream
orderings. Section~\ref{sec:ablation} uses the \texttt{rhit} pair as a
counterexample to treating state cohesion as sufficient for easier downstream work. Taken together, these analyses
motivate distinguishing internal state sharing from the behavioral surface as an
interpretive framework. They neither establish two statistically independent layers nor
rule out measurement noise.

%% file: appendix_block_tables.tex
\begin{table}[H]
\centering
\scriptsize
\renewcommand{\arraystretch}{1.10}
\setlength{\tabcolsep}{2.3pt}
\caption{Analysability: Source concentration. Component means and block associations.}
\label{tab:app-analysability-source_concentration}
\begin{tabularx}{\textwidth}{@{}l*{9}{>{\centering\arraybackslash}X}@{}}
\toprule
Component & DeepSeek V4 Flash & DeepSeek V4 Pro & GLM 5.1 & GLM 5.2 & HY3 & Kimi K2.7 Code & MiniMax M3 & GPT-5.6 Sol & Claude Opus 5 \\
\midrule
Largest-file share (\%) & 81.93 & 93.15 & 91.18 & 47.38 & 74.70 & 99.18 & 70.63 & 96.47 & 33.41 \\
Top-3-file share (\%) & 96.91 & 99.52 & 96.34 & 72.95 & 87.45 & 99.68 & 82.15 & 99.48 & 62.72 \\
Mean file LOC & 874.7 & 1,014 & 924.4 & 367.3 & 616.0 & 936.1 & 811.0 & 459.7 & 392.5 \\
Largest file LOC & 1,104 & 1,232 & 1,117 & 743.3 & 731.9 & 1,033 & 977.3 & 558.2 & 1,053 \\
Source files & 2.769 & 1.615 & 2.231 & 8.308 & 4.154 & 1.385 & 6.308 & 1.538 & 10.00 \\
\midrule
Analysability score Partial $R^2$ & \multicolumn{3}{c}{DeepSeek V4 Flash: 4.88\%} & \multicolumn{3}{c}{HY3: 4.35\%} & \multicolumn{3}{c}{Kimi K2.7 Code: 12.04\%} \\
\bottomrule
\end{tabularx}
\end{table}

\begin{table}[H]
\centering
\scriptsize
\renewcommand{\arraystretch}{1.10}
\setlength{\tabcolsep}{2.3pt}
\caption{Analysability: Repository topology. Component means and block associations.}
\label{tab:app-analysability-project_topology}
\begin{tabularx}{\textwidth}{@{}l*{9}{>{\centering\arraybackslash}X}@{}}
\toprule
Component & DeepSeek V4 Flash & DeepSeek V4 Pro & GLM 5.1 & GLM 5.2 & HY3 & Kimi K2.7 Code & MiniMax M3 & GPT-5.6 Sol & Claude Opus 5 \\
\midrule
Root source (\%) & 59.29 & 71.15 & 53.85 & 31.02 & 30.77 & 78.21 & 36.26 & 95.19 & 30.00 \\
Source directories & 1.692 & 1.231 & 1.231 & 1.385 & 1.231 & 1.231 & 3.769 & 1.231 & 1.462 \\
Maximum depth & 0.692 & 0.462 & 0.692 & 0.846 & 0.923 & 0.385 & 1.077 & 0.231 & 0.923 \\
Largest-file share (\%) & 81.93 & 93.15 & 91.18 & 47.38 & 74.70 & 99.18 & 70.63 & 96.47 & 33.41 \\
Top-3-file share (\%) & 96.91 & 99.52 & 96.34 & 72.95 & 87.45 & 99.68 & 82.15 & 99.48 & 62.72 \\
\midrule
Analysability score Partial $R^2$ & \multicolumn{3}{c}{DeepSeek V4 Flash: 4.97\%} & \multicolumn{3}{c}{HY3: 2.71\%} & \multicolumn{3}{c}{Kimi K2.7 Code: 8.83\%} \\
\bottomrule
\end{tabularx}
\end{table}

\begin{table}[H]
\centering
\scriptsize
\renewcommand{\arraystretch}{1.10}
\setlength{\tabcolsep}{2.3pt}
\caption{Analysability: Structural decomposition. Component means and block associations.}
\label{tab:app-analysability-structural_decomposition}
\begin{tabularx}{\textwidth}{@{}l*{9}{>{\centering\arraybackslash}X}@{}}
\toprule
Component & DeepSeek V4 Flash & DeepSeek V4 Pro & GLM 5.1 & GLM 5.2 & HY3 & Kimi K2.7 Code & MiniMax M3 & GPT-5.6 Sol & Claude Opus 5 \\
\midrule
Source files & 2.769 & 1.615 & 2.231 & 8.308 & 4.154 & 1.385 & 6.308 & 1.538 & 10.00 \\
Functions/KLOC & 38.93 & 41.54 & 43.53 & 49.22 & 42.78 & 47.27 & 36.76 & 56.59 & 40.33 \\
Types/KLOC & 4.118 & 4.668 & 6.657 & 5.556 & 6.675 & 3.590 & 6.910 & 4.617 & 6.579 \\
Mean file LOC & 874.7 & 1,014 & 924.4 & 367.3 & 616.0 & 936.1 & 811.0 & 459.7 & 392.5 \\
Largest-file share (\%) & 81.93 & 93.15 & 91.18 & 47.38 & 74.70 & 99.18 & 70.63 & 96.47 & 33.41 \\
\midrule
Analysability score Partial $R^2$ & \multicolumn{3}{c}{DeepSeek V4 Flash: 9.93\%} & \multicolumn{3}{c}{HY3: 11.36\%} & \multicolumn{3}{c}{Kimi K2.7 Code: 5.66\%} \\
\bottomrule
\end{tabularx}
\end{table}

\begin{table}[H]
\centering
\scriptsize
\setlength{\tabcolsep}{2.2pt}
\caption{Analysability: Lexical readability. Component means and block associations.}
\label{tab:app-analysability-lexical_readability}
\begin{tabularx}{\textwidth}{@{}l*{9}{>{\centering\arraybackslash}X}@{}}
\toprule
Component & DeepSeek V4 Flash & DeepSeek V4 Pro & GLM 5.1 & GLM 5.2 & HY3 & Kimi K2.7 Code & MiniMax M3 & GPT-5.6 Sol & Claude Opus 5 \\
\midrule
Comment lines (\%) & 1.563 & 3.295 & 2.972 & 3.790 & 6.022 & 1.460 & 5.208 & 2.353 & 2.255 \\
Blank lines (\%) & 10.45 & 12.16 & 10.77 & 6.564 & 8.177 & 10.06 & 8.953 & 5.287 & 6.405 \\
Long lines (\%) & 0.835 & 1.396 & 1.818 & 3.935 & 1.066 & 2.237 & 1.205 & 5.960 & 0.758 \\
Mean line length & 27.80 & 31.49 & 33.44 & 43.42 & 32.89 & 35.11 & 30.44 & 43.71 & 27.13 \\
Maximum indent & 30.08 & 29.85 & 30.38 & 28.62 & 27.08 & 30.38 & 31.31 & 24.38 & 33.92 \\
Duplicate lines (\%) & 21.13 & 20.11 & 19.17 & 17.12 & 16.67 & 15.57 & 18.33 & 5.738 & 17.91 \\
\midrule
Analysability score Partial $R^2$ & \multicolumn{3}{c}{DeepSeek V4 Flash: 1.95\%} & \multicolumn{3}{c}{HY3: 7.92\%} & \multicolumn{3}{c}{Kimi K2.7 Code: 6.87\%} \\
\bottomrule
\end{tabularx}
\end{table}

\begin{table}[H]
\centering
\scriptsize
\setlength{\tabcolsep}{2.2pt}
\caption{Analysability: Project scale. Component means and block associations.}
\label{tab:app-analysability-project_size}
\begin{tabularx}{\textwidth}{@{}l*{9}{>{\centering\arraybackslash}X}@{}}
\toprule
Component & DeepSeek V4 Flash & DeepSeek V4 Pro & GLM 5.1 & GLM 5.2 & HY3 & Kimi K2.7 Code & MiniMax M3 & GPT-5.6 Sol & Claude Opus 5 \\
\midrule
Nonblank LOC & 1,272 & 1,215 & 1,165 & 1,865 & 1,074 & 940.5 & 1,719 & 637.0 & 3,149 \\
Source files & 2.769 & 1.615 & 2.231 & 8.308 & 4.154 & 1.385 & 6.308 & 1.538 & 10.00 \\
Source directories & 1.692 & 1.231 & 1.231 & 1.385 & 1.231 & 1.231 & 3.769 & 1.231 & 1.462 \\
Functions & 64.08 & 48.54 & 45.92 & 97.54 & 45.85 & 40.54 & 73.92 & 36.69 & 126.1 \\
Type definitions & 5.462 & 5.538 & 7.077 & 10.69 & 7.000 & 3.692 & 10.31 & 3.538 & 18.15 \\
\midrule
Analysability score Partial $R^2$ & \multicolumn{3}{c}{DeepSeek V4 Flash: 10.18\%} & \multicolumn{3}{c}{HY3: 8.32\%} & \multicolumn{3}{c}{Kimi K2.7 Code: 3.83\%} \\
\bottomrule
\end{tabularx}
\end{table}

\begin{table}[H]
\centering
\scriptsize
\setlength{\tabcolsep}{2.2pt}
\caption{Analysability: Entrypoint visibility. Component means and block associations.}
\label{tab:app-analysability-entrypoint_visibility}
\begin{tabularx}{\textwidth}{@{}l*{9}{>{\centering\arraybackslash}X}@{}}
\toprule
Component & DeepSeek V4 Flash & DeepSeek V4 Pro & GLM 5.1 & GLM 5.2 & HY3 & Kimi K2.7 Code & MiniMax M3 & GPT-5.6 Sol & Claude Opus 5 \\
\midrule
Entry files & 0.846 & 0.538 & 0.538 & 1.154 & 0.462 & 0.231 & 0.538 & 0.154 & 1.154 \\
Root source (\%) & 59.29 & 71.15 & 53.85 & 31.02 & 30.77 & 78.21 & 36.26 & 95.19 & 30.00 \\
Maximum depth & 0.692 & 0.462 & 0.692 & 0.846 & 0.923 & 0.385 & 1.077 & 0.231 & 0.923 \\
Source directories & 1.692 & 1.231 & 1.231 & 1.385 & 1.231 & 1.231 & 3.769 & 1.231 & 1.462 \\
\midrule
Analysability score Partial $R^2$ & \multicolumn{3}{c}{DeepSeek V4 Flash: 2.11\%} & \multicolumn{3}{c}{HY3: 0.56\%} & \multicolumn{3}{c}{Kimi K2.7 Code: 5.45\%} \\
\bottomrule
\end{tabularx}
\end{table}

\begin{table}[H]
\centering
\scriptsize
\setlength{\tabcolsep}{2.2pt}
\caption{Analysability: Support scaffolding. Component means and block associations.}
\label{tab:app-analysability-support_scaffolding}
\begin{tabularx}{\textwidth}{@{}l*{9}{>{\centering\arraybackslash}X}@{}}
\toprule
Component & DeepSeek V4 Flash & DeepSeek V4 Pro & GLM 5.1 & GLM 5.2 & HY3 & Kimi K2.7 Code & MiniMax M3 & GPT-5.6 Sol & Claude Opus 5 \\
\midrule
Test source (\%) & 1.923 & 0.000 & 2.564 & 0.496 & 0.855 & 2.564 & 0.721 & 1.923 & 0.615 \\
Documentation files & 4.462 & 4.462 & 4.462 & 4.462 & 4.462 & 4.462 & 4.462 & 4.462 & 4.692 \\
Manifests & 0.923 & 0.615 & 0.692 & 0.846 & 0.462 & 0.385 & 0.538 & 0.308 & 0.923 \\
Entry files & 0.846 & 0.538 & 0.538 & 1.154 & 0.462 & 0.231 & 0.538 & 0.154 & 1.154 \\
\midrule
Analysability score Partial $R^2$ & \multicolumn{3}{c}{DeepSeek V4 Flash: 2.53\%} & \multicolumn{3}{c}{HY3: 6.44\%} & \multicolumn{3}{c}{Kimi K2.7 Code: 5.40\%} \\
\bottomrule
\end{tabularx}
\end{table}

\begin{table}[H]
\centering
\scriptsize
\setlength{\tabcolsep}{2.2pt}
\caption{Analysability: Control-flow density. Component means and block associations.}
\label{tab:app-analysability-control_flow_density}
\begin{tabularx}{\textwidth}{@{}l*{9}{>{\centering\arraybackslash}X}@{}}
\toprule
Component & DeepSeek V4 Flash & DeepSeek V4 Pro & GLM 5.1 & GLM 5.2 & HY3 & Kimi K2.7 Code & MiniMax M3 & GPT-5.6 Sol & Claude Opus 5 \\
\midrule
Branches/KLOC & 276.1 & 230.1 & 288.7 & 243.6 & 250.8 & 242.3 & 225.6 & 414.5 & 201.7 \\
Maximum indent & 30.08 & 29.85 & 30.38 & 28.62 & 27.08 & 30.38 & 31.31 & 24.38 & 33.92 \\
Maximum brace depth & 7.154 & 4.000 & 5.385 & 7.154 & 4.769 & 3.846 & 5.615 & 3.231 & 8.462 \\
\midrule
Analysability score Partial $R^2$ & \multicolumn{3}{c}{DeepSeek V4 Flash: 1.26\%} & \multicolumn{3}{c}{HY3: 7.50\%} & \multicolumn{3}{c}{Kimi K2.7 Code: 17.34\%} \\
\bottomrule
\end{tabularx}
\end{table}

\begin{table}[H]
\centering
\scriptsize
\setlength{\tabcolsep}{2.2pt}
\caption{Analysability: Cross-file coupling. Component means and block associations.}
\label{tab:app-analysability-cross_file_coupling}
\begin{tabularx}{\textwidth}{@{}l*{9}{>{\centering\arraybackslash}X}@{}}
\toprule
Component & DeepSeek V4 Flash & DeepSeek V4 Pro & GLM 5.1 & GLM 5.2 & HY3 & Kimi K2.7 Code & MiniMax M3 & GPT-5.6 Sol & Claude Opus 5 \\
\midrule
Imports/KLOC & 3.822 & 8.230 & 4.733 & 9.087 & 11.62 & 7.891 & 10.31 & 3.769 & 5.845 \\
Shared identifiers (\%) & 8.729 & 3.873 & 5.853 & 24.76 & 12.60 & 0.803 & 14.35 & 1.787 & 31.14 \\
Mean identifier span & 0.918 & 0.520 & 0.593 & 2.393 & 1.093 & 0.183 & 1.431 & 0.200 & 2.756 \\
Source files & 2.769 & 1.615 & 2.231 & 8.308 & 4.154 & 1.385 & 6.308 & 1.538 & 10.00 \\
\midrule
Analysability score Partial $R^2$ & \multicolumn{3}{c}{DeepSeek V4 Flash: 4.17\%} & \multicolumn{3}{c}{HY3: 3.99\%} & \multicolumn{3}{c}{Kimi K2.7 Code: 10.09\%} \\
\bottomrule
\end{tabularx}
\end{table}

\begin{table}[H]
\centering
\scriptsize
\setlength{\tabcolsep}{2.2pt}
\caption{Reusability: Repository navigation layout. Component means and block associations.}
\label{tab:app-reusability-ecosystem_navigation_layout}
\begin{tabularx}{\textwidth}{@{}l*{9}{>{\centering\arraybackslash}X}@{}}
\toprule
Component & DeepSeek V4 Flash & DeepSeek V4 Pro & GLM 5.1 & GLM 5.2 & HY3 & Kimi K2.7 Code & MiniMax M3 & GPT-5.6 Sol & Claude Opus 5 \\
\midrule
Root source (\%) & 59.29 & 71.15 & 53.85 & 31.02 & 30.77 & 78.21 & 36.26 & 95.19 & 30.00 \\
Source directories & 1.69 & 1.23 & 1.23 & 1.38 & 1.23 & 1.23 & 3.77 & 1.23 & 1.46 \\
Visible files & 17.08 & 15.85 & 16.31 & 23.46 & 18.08 & 15.15 & 21.62 & 15.15 & 26.08 \\
Files & 2.77 & 1.62 & 2.23 & 8.31 & 4.15 & 1.38 & 6.31 & 1.54 & 10.00 \\
Maximum depth & 0.69 & 0.46 & 0.69 & 0.85 & 0.92 & 0.38 & 1.08 & 0.23 & 0.92 \\
Entry files & 0.85 & 0.54 & 0.54 & 1.15 & 0.46 & 0.23 & 0.54 & 0.15 & 1.15 \\
\midrule
Source reuse share Partial $R^2$ & \multicolumn{3}{c}{DeepSeek V4 Flash: 11.45\%} & \multicolumn{3}{c}{HY3: 10.25\%} & \multicolumn{3}{c}{Kimi K2.7 Code: 7.63\%} \\
Construction tokens Partial $R^2$ & \multicolumn{3}{c}{DeepSeek V4 Flash: 6.03\%} & \multicolumn{3}{c}{HY3: 5.97\%} & \multicolumn{3}{c}{Kimi K2.7 Code: 3.97\%} \\
\bottomrule
\end{tabularx}
\end{table}

\begin{table}[H]
\centering
\scriptsize
\setlength{\tabcolsep}{2.2pt}
\caption{Reusability: Public-entry Responsibility. Component means and block associations.}
\label{tab:app-reusability-public_entry_observation_cost}
\begin{tabularx}{\textwidth}{@{}l*{9}{>{\centering\arraybackslash}X}@{}}
\toprule
Component & DeepSeek V4 Flash & DeepSeek V4 Pro & GLM 5.1 & GLM 5.2 & HY3 & Kimi K2.7 Code & MiniMax M3 & GPT-5.6 Sol & Claude Opus 5 \\
\midrule
Entry LOC share (\%) & 23.26 & 24.33 & 25.47 & 16.11 & 28.58 & 22.19 & 20.93 & 23.06 & 17.20 \\
Entry branch share (\%) & 25.52 & 25.48 & 24.44 & 14.65 & 31.63 & 23.38 & 22.38 & 23.11 & 16.74 \\
Observable-path functions (\%) & 32.32 & 33.84 & 26.28 & 18.61 & 32.00 & 22.93 & 25.25 & 27.81 & 23.74 \\
Pure-core functions (\%) & 51.92 & 57.19 & 58.32 & 56.55 & 53.96 & 61.31 & 66.20 & 62.54 & 52.32 \\
\midrule
Source reuse share Partial $R^2$ & \multicolumn{3}{c}{DeepSeek V4 Flash: 0.77\%} & \multicolumn{3}{c}{HY3: 3.67\%} & \multicolumn{3}{c}{Kimi K2.7 Code: 8.49\%} \\
Construction tokens Partial $R^2$ & \multicolumn{3}{c}{DeepSeek V4 Flash: 11.72\%} & \multicolumn{3}{c}{HY3: 3.13\%} & \multicolumn{3}{c}{Kimi K2.7 Code: 7.30\%} \\
\bottomrule
\end{tabularx}
\end{table}

\begin{table}[H]
\centering
\scriptsize
\setlength{\tabcolsep}{2.2pt}
\caption{Reusability: Machine-result contract. Component means and block associations.}
\label{tab:app-reusability-machine_result_contract}
\begin{tabularx}{\textwidth}{@{}l*{9}{>{\centering\arraybackslash}X}@{}}
\toprule
Component & DeepSeek V4 Flash & DeepSeek V4 Pro & GLM 5.1 & GLM 5.2 & HY3 & Kimi K2.7 Code & MiniMax M3 & GPT-5.6 Sol & Claude Opus 5 \\
\midrule
Direct output (\%) & 28.38 & 44.33 & 58.32 & 46.25 & 48.72 & 48.38 & 36.93 & 51.24 & 47.66 \\
Output functions (\%) & 24.75 & 25.32 & 19.08 & 12.47 & 14.87 & 16.70 & 16.80 & 22.19 & 10.81 \\
Renderer coverage (\%) & 57.29 & 37.19 & 40.54 & 47.44 & 63.78 & 33.33 & 70.81 & 61.54 & 24.58 \\
Route replication (\%) & 3.846 & 0.233 & 3.846 & 7.890 & 3.846 & 0.350 & 4.188 & 0.000 & 7.692 \\
\midrule
Source reuse share Partial $R^2$ & \multicolumn{3}{c}{DeepSeek V4 Flash: 10.77\%} & \multicolumn{3}{c}{HY3: 5.08\%} & \multicolumn{3}{c}{Kimi K2.7 Code: 6.78\%} \\
Construction tokens Partial $R^2$ & \multicolumn{3}{c}{DeepSeek V4 Flash: 6.25\%} & \multicolumn{3}{c}{HY3: 9.44\%} & \multicolumn{3}{c}{Kimi K2.7 Code: 0.89\%} \\
\bottomrule
\end{tabularx}
\end{table}

\begin{table}[H]
\centering
\scriptsize
\setlength{\tabcolsep}{2.2pt}
\caption{Testability: Layout recoverability. Component means and block associations.}
\label{tab:app-testability-layout_recoverability}
\begin{tabularx}{\textwidth}{@{}l*{9}{>{\centering\arraybackslash}X}@{}}
\toprule
Component & DeepSeek V4 Flash & DeepSeek V4 Pro & GLM 5.1 & GLM 5.2 & HY3 & Kimi K2.7 Code & MiniMax M3 & GPT-5.6 Sol & Claude Opus 5 \\
\midrule
Root source (\%) & 71.43 & 71.43 & 57.14 & 42.86 & 42.86 & 85.71 & 24.49 & 100.0 & 28.57 \\
Maximum depth & 0.286 & 0.286 & 0.571 & 0.571 & 0.714 & 0.143 & 1.000 & 0.000 & 0.714 \\
Largest-file share (\%) & 82.48 & 95.49 & 100.0 & 49.36 & 78.68 & 100.0 & 79.04 & 100.0 & 42.47 \\
Top-3-file share (\%) & 95.60 & 99.16 & 100.0 & 72.53 & 89.71 & 100.0 & 88.82 & 100.0 & 68.87 \\
\midrule
Construction tokens Partial $R^2$ & \multicolumn{3}{c}{DeepSeek V4 Flash: 3.62\%} & \multicolumn{3}{c}{HY3: 1.03\%} & \multicolumn{3}{c}{Kimi K2.7 Code: 0.35\%} \\
\bottomrule
\end{tabularx}
\end{table}

\begin{table}[H]
\centering
\scriptsize
\setlength{\tabcolsep}{2.2pt}
\caption{Testability: Manual output assembly. Component means and block associations.}
\label{tab:app-testability-manual_output_assembly_burden}
\begin{tabularx}{\textwidth}{@{}l*{9}{>{\centering\arraybackslash}X}@{}}
\toprule
Component & DeepSeek V4 Flash & DeepSeek V4 Pro & GLM 5.1 & GLM 5.2 & HY3 & Kimi K2.7 Code & MiniMax M3 & GPT-5.6 Sol & Claude Opus 5 \\
\midrule
Manual serializer (\%) & 63.81 & 41.74 & 39.52 & 26.67 & 39.29 & 20.95 & 60.71 & 28.57 & 53.57 \\
Machine/human commands (\%) & 85.71 & 57.14 & 71.43 & 57.14 & 71.43 & 42.86 & 50.00 & 85.71 & 61.90 \\
Manual JSON output sites & 1.286 & 3.857 & 2.571 & 3.857 & 1.143 & 0.857 & 1.429 & 1.429 & 1.429 \\
\midrule
Construction tokens Partial $R^2$ & \multicolumn{3}{c}{DeepSeek V4 Flash: 7.17\%} & \multicolumn{3}{c}{HY3: 0.14\%} & \multicolumn{3}{c}{Kimi K2.7 Code: 0.01\%} \\
\bottomrule
\end{tabularx}
\end{table}

\begin{table}[H]
\centering
\scriptsize
\setlength{\tabcolsep}{2.2pt}
\caption{Testability: Output-boundary leakage. Component means and block associations.}
\label{tab:app-testability-output_boundary_leakage}
\begin{tabularx}{\textwidth}{@{}l*{9}{>{\centering\arraybackslash}X}@{}}
\toprule
Component & DeepSeek V4 Flash & DeepSeek V4 Pro & GLM 5.1 & GLM 5.2 & HY3 & Kimi K2.7 Code & MiniMax M3 & GPT-5.6 Sol & Claude Opus 5 \\
\midrule
Manual serializer (\%) & 63.81 & 41.74 & 39.52 & 26.67 & 39.29 & 20.95 & 60.71 & 28.57 & 53.57 \\
Machine/human commands (\%) & 85.71 & 57.14 & 71.43 & 57.14 & 71.43 & 42.86 & 50.00 & 85.71 & 61.90 \\
Output outside helper (\%) & 46.79 & 65.95 & 72.56 & 54.95 & 49.30 & 48.19 & 43.51 & 86.33 & 88.31 \\
\midrule
Construction tokens Partial $R^2$ & \multicolumn{3}{c}{DeepSeek V4 Flash: 10.29\%} & \multicolumn{3}{c}{HY3: 0.01\%} & \multicolumn{3}{c}{Kimi K2.7 Code: 0.04\%} \\
\bottomrule
\end{tabularx}
\end{table}

\begin{table}[H]
\centering
\scriptsize
\setlength{\tabcolsep}{2.2pt}
\caption{Testability: Input-boundary leakage. Component means and block associations.}
\label{tab:app-testability-input_boundary_leakage}
\begin{tabularx}{\textwidth}{@{}l*{9}{>{\centering\arraybackslash}X}@{}}
\toprule
Component & DeepSeek V4 Flash & DeepSeek V4 Pro & GLM 5.1 & GLM 5.2 & HY3 & Kimi K2.7 Code & MiniMax M3 & GPT-5.6 Sol & Claude Opus 5 \\
\midrule
CLI outside entry (\%) & 14.29 & 7.143 & 14.29 & 21.43 & 22.14 & 14.29 & 14.29 & 0.000 & 21.43 \\
CLI branch share (\%) & 22.63 & 5.690 & 13.98 & 4.625 & 20.86 & 5.022 & 12.51 & 20.80 & 8.974 \\
Option interleaving (\%) & 0.000 & 0.000 & 0.000 & 0.000 & 0.000 & 14.29 & 0.000 & 14.29 & 0.000 \\
Post-dispatch options (\%) & 28.57 & 2.857 & 0.000 & 0.000 & 14.29 & 9.091 & 0.000 & 10.20 & 0.000 \\
\midrule
Construction tokens Partial $R^2$ & \multicolumn{3}{c}{DeepSeek V4 Flash: 0.37\%} & \multicolumn{3}{c}{HY3: 0.06\%} & \multicolumn{3}{c}{Kimi K2.7 Code: 0.84\%} \\
\bottomrule
\end{tabularx}
\end{table}

\begin{table}[H]
\centering
\scriptsize
\setlength{\tabcolsep}{2.2pt}
\caption{Testability: Deep termination. Component means and block associations.}
\label{tab:app-testability-deep_termination_burden}
\begin{tabularx}{\textwidth}{@{}l*{9}{>{\centering\arraybackslash}X}@{}}
\toprule
Component & DeepSeek V4 Flash & DeepSeek V4 Pro & GLM 5.1 & GLM 5.2 & HY3 & Kimi K2.7 Code & MiniMax M3 & GPT-5.6 Sol & Claude Opus 5 \\
\midrule
Termination outside entry (\%) & 14.29 & 15.24 & 16.67 & 37.53 & 28.57 & 27.82 & 22.08 & 41.07 & 47.14 \\
Termination mixed logic (\%) & 50.00 & 64.29 & 85.71 & 39.68 & 35.71 & 61.90 & 28.57 & 38.10 & 39.73 \\
Termination branch share (\%) & 19.39 & 17.67 & 16.12 & 4.706 & 2.807 & 13.34 & 2.127 & 14.64 & 7.351 \\
\midrule
Construction tokens Partial $R^2$ & \multicolumn{3}{c}{DeepSeek V4 Flash: 1.73\%} & \multicolumn{3}{c}{HY3: 0.01\%} & \multicolumn{3}{c}{Kimi K2.7 Code: 0.04\%} \\
\bottomrule
\end{tabularx}
\end{table}

\begin{table}[H]
\centering
\scriptsize
\setlength{\tabcolsep}{2.2pt}
\caption{Testability: Hidden context. Component means and block associations.}
\label{tab:app-testability-hidden_context_burden}
\begin{tabularx}{\textwidth}{@{}l*{9}{>{\centering\arraybackslash}X}@{}}
\toprule
Component & DeepSeek V4 Flash & DeepSeek V4 Pro & GLM 5.1 & GLM 5.2 & HY3 & Kimi K2.7 Code & MiniMax M3 & GPT-5.6 Sol & Claude Opus 5 \\
\midrule
Hidden-context functions (\%) & 6.651 & 9.585 & 3.898 & 2.083 & 2.525 & 3.934 & 1.860 & 4.505 & 2.405 \\
Hidden-context files (\%) & 42.86 & 78.57 & 42.86 & 21.04 & 44.44 & 57.14 & 32.65 & 57.14 & 28.21 \\
Hidden-context seam deficit & 0.157 & 0.429 & 0.155 & 0.250 & 0.500 & 0.405 & 0.143 & 0.071 & 0.360 \\
\midrule
Construction tokens Partial $R^2$ & \multicolumn{3}{c}{DeepSeek V4 Flash: 0.35\%} & \multicolumn{3}{c}{HY3: 1.54\%} & \multicolumn{3}{c}{Kimi K2.7 Code: 0.00\%} \\
\bottomrule
\end{tabularx}
\end{table}

\begin{table}[H]
\centering
\scriptsize
\setlength{\tabcolsep}{2.2pt}
\caption{Testability: Effect-boundary entanglement. Component means and block associations.}
\label{tab:app-testability-effect_boundary_entanglement}
\begin{tabularx}{\textwidth}{@{}l*{9}{>{\centering\arraybackslash}X}@{}}
\toprule
Component & DeepSeek V4 Flash & DeepSeek V4 Pro & GLM 5.1 & GLM 5.2 & HY3 & Kimi K2.7 Code & MiniMax M3 & GPT-5.6 Sol & Claude Opus 5 \\
\midrule
Effect mixed logic (\%) & 81.55 & 96.43 & 95.92 & 94.05 & 79.37 & 94.76 & 94.13 & 98.57 & 76.79 \\
Effect branch share (\%) & 39.41 & 36.07 & 22.43 & 19.02 & 26.13 & 23.46 & 24.64 & 37.31 & 18.56 \\
Effect seam parameters (\%) & 66.64 & 69.13 & 75.41 & 77.38 & 53.33 & 77.01 & 66.67 & 94.29 & 64.25 \\
\midrule
Construction tokens Partial $R^2$ & \multicolumn{3}{c}{DeepSeek V4 Flash: 0.05\%} & \multicolumn{3}{c}{HY3: 0.67\%} & \multicolumn{3}{c}{Kimi K2.7 Code: 0.26\%} \\
\bottomrule
\end{tabularx}
\end{table}

\begin{table}[H]
\centering
\scriptsize
\setlength{\tabcolsep}{2.2pt}
\caption{Testability: Entry-core entanglement. Component means and block associations.}
\label{tab:app-testability-entry_core_entanglement}
\begin{tabularx}{\textwidth}{@{}l*{9}{>{\centering\arraybackslash}X}@{}}
\toprule
Component & DeepSeek V4 Flash & DeepSeek V4 Pro & GLM 5.1 & GLM 5.2 & HY3 & Kimi K2.7 Code & MiniMax M3 & GPT-5.6 Sol & Claude Opus 5 \\
\midrule
Entry mixed responsibility (\%) & 80.25 & 76.53 & 80.20 & 44.88 & 59.29 & 67.62 & 71.10 & 100.0 & 47.02 \\
Entry branch share (\%) & 35.34 & 23.09 & 30.28 & 15.46 & 30.22 & 20.66 & 26.61 & 27.48 & 19.11 \\
Entry effects (\%) & 45.93 & 39.35 & 38.84 & 39.64 & 21.63 & 48.98 & 39.82 & 34.97 & 23.85 \\
\midrule
Construction tokens Partial $R^2$ & \multicolumn{3}{c}{DeepSeek V4 Flash: 0.20\%} & \multicolumn{3}{c}{HY3: 0.01\%} & \multicolumn{3}{c}{Kimi K2.7 Code: 0.09\%} \\
\bottomrule
\end{tabularx}
\end{table}

\begin{table}[H]
\centering
\scriptsize
\setlength{\tabcolsep}{1.7pt}
\caption{Testability: Behavior monolith. Component means and block associations.}
\label{tab:app-testability-behavior_monolith}
\begin{tabularx}{\textwidth}{@{}l*{9}{>{\centering\arraybackslash}X}@{}}
\toprule
Component & DeepSeek V4 Flash & DeepSeek V4 Pro & GLM 5.1 & GLM 5.2 & HY3 & Kimi K2.7 Code & MiniMax M3 & GPT-5.6 Sol & Claude Opus 5 \\
\midrule
Largest function dominance (\%) & 16.57 & 5.534 & 7.168 & 3.662 & 9.656 & 7.843 & 7.295 & 15.18 & 9.470 \\
Largest branch-function dominance (\%) & 17.21 & 4.407 & 12.23 & 7.008 & 13.72 & 4.023 & 10.41 & 16.66 & 10.48 \\
Largest behavior-function dominance (\%) & 17.27 & 9.720 & 11.96 & 6.077 & 11.91 & 5.686 & 8.904 & 15.71 & 10.63 \\
\midrule
Construction tokens Partial $R^2$ & \multicolumn{3}{c}{DeepSeek V4 Flash: 1.56\%} & \multicolumn{3}{c}{HY3: 3.99\%} & \multicolumn{3}{c}{Kimi K2.7 Code: 0.31\%} \\
\bottomrule
\end{tabularx}
\end{table}

\begin{table}[H]
\centering
\scriptsize
\setlength{\tabcolsep}{2.2pt}
\caption{Testability: Control-state complexity. Component means and block associations.}
\label{tab:app-testability-control_state_burden}
\begin{tabularx}{\textwidth}{@{}l*{9}{>{\centering\arraybackslash}X}@{}}
\toprule
Component & DeepSeek V4 Flash & DeepSeek V4 Pro & GLM 5.1 & GLM 5.2 & HY3 & Kimi K2.7 Code & MiniMax M3 & GPT-5.6 Sol & Claude Opus 5 \\
\midrule
CCN p90 & 18.89 & 18.24 & 17.30 & 11.70 & 18.51 & 14.53 & 18.83 & 24.59 & 11.77 \\
Argument count p90 & 3.571 & 4.443 & 3.029 & 4.014 & 4.486 & 4.086 & 3.971 & 3.229 & 2.929 \\
Mutable global state/KLOC & 1.660 & 1.181 & 1.775 & 0.436 & 1.166 & 0.000 & 1.521 & 0.845 & 1.579 \\
\midrule
Construction tokens Partial $R^2$ & \multicolumn{3}{c}{DeepSeek V4 Flash: 0.50\%} & \multicolumn{3}{c}{HY3: 0.00\%} & \multicolumn{3}{c}{Kimi K2.7 Code: 0.37\%} \\
\bottomrule
\end{tabularx}
\end{table}

\begin{table}[H]
\centering
\scriptsize
\setlength{\tabcolsep}{2.2pt}
\caption{Testability: Dependency topology. Component means and block associations.}
\label{tab:app-testability-dependency_topology_burden}
\begin{tabularx}{\textwidth}{@{}l*{9}{>{\centering\arraybackslash}X}@{}}
\toprule
Component & DeepSeek V4 Flash & DeepSeek V4 Pro & GLM 5.1 & GLM 5.2 & HY3 & Kimi K2.7 Code & MiniMax M3 & GPT-5.6 Sol & Claude Opus 5 \\
\midrule
Dependency density & 0.000 & 0.048 & 0.000 & 0.059 & 0.020 & 0.000 & 0.064 & 0.000 & 0.056 \\
Module fanout (\%) & 0.000 & 14.29 & 0.000 & 40.82 & 14.29 & 0.000 & 14.29 & 0.000 & 42.60 \\
Cycle nodes (\%) & 0.000 & 0.000 & 0.000 & 0.000 & 0.000 & 0.000 & 0.000 & 0.000 & 0.000 \\
Shared identifiers (\%) & 6.355 & 2.249 & 0.000 & 21.79 & 10.25 & 0.000 & 10.45 & 0.000 & 28.60 \\
\midrule
Construction tokens Partial $R^2$ & \multicolumn{3}{c}{DeepSeek V4 Flash: 0.68\%} & \multicolumn{3}{c}{HY3: 0.09\%} & \multicolumn{3}{c}{Kimi K2.7 Code: 0.55\%} \\
\bottomrule
\end{tabularx}
\end{table}

\begin{table}[H]
\centering
\scriptsize
\setlength{\tabcolsep}{2.2pt}
\caption{Testability: Lexical complexity. Component means and block associations.}
\label{tab:app-testability-lexical_complexity_burden}
\begin{tabularx}{\textwidth}{@{}l*{9}{>{\centering\arraybackslash}X}@{}}
\toprule
Component & DeepSeek V4 Flash & DeepSeek V4 Pro & GLM 5.1 & GLM 5.2 & HY3 & Kimi K2.7 Code & MiniMax M3 & GPT-5.6 Sol & Claude Opus 5 \\
\midrule
Mean line length & 29.71 & 30.18 & 34.34 & 41.48 & 32.65 & 36.06 & 32.56 & 45.92 & 27.57 \\
Maximum line length & 150.4 & 171.0 & 173.7 & 1,650 & 223.1 & 605.3 & 156.6 & 537.3 & 899.0 \\
Maximum brace depth & 5.429 & 4.143 & 4.286 & 7.000 & 5.429 & 3.143 & 5.143 & 1.714 & 8.000 \\
Duplicate lines (\%) & 19.34 & 22.87 & 17.66 & 13.59 & 17.77 & 15.68 & 16.53 & 4.368 & 18.57 \\
\midrule
Construction tokens Partial $R^2$ & \multicolumn{3}{c}{DeepSeek V4 Flash: 3.58\%} & \multicolumn{3}{c}{HY3: 0.00\%} & \multicolumn{3}{c}{Kimi K2.7 Code: 0.42\%} \\
\bottomrule
\end{tabularx}
\end{table}

\begin{table}[H]
\centering
\scriptsize
\setlength{\tabcolsep}{2.2pt}
\caption{Testability: Machine-command surface. Component means and block associations.}
\label{tab:app-testability-machine_command_count}
\begin{tabularx}{\textwidth}{@{}l*{9}{>{\centering\arraybackslash}X}@{}}
\toprule
Component & DeepSeek V4 Flash & DeepSeek V4 Pro & GLM 5.1 & GLM 5.2 & HY3 & Kimi K2.7 Code & MiniMax M3 & GPT-5.6 Sol & Claude Opus 5 \\
\midrule
Machine commands & 2.714 & 0.714 & 0.857 & 0.857 & 1.857 & 1.429 & 0.714 & 1.143 & 1.571 \\
\midrule
Construction tokens Partial $R^2$ & \multicolumn{3}{c}{DeepSeek V4 Flash: 9.86\%} & \multicolumn{3}{c}{HY3: 0.04\%} & \multicolumn{3}{c}{Kimi K2.7 Code: 0.54\%} \\
\bottomrule
\end{tabularx}
\end{table}

\begin{table}[H]
\centering
\scriptsize
\setlength{\tabcolsep}{2.2pt}
\caption{Testability: Effect-behavior locality. Component means and block associations.}
\label{tab:app-testability-effect_behavior_locality}
\begin{tabularx}{\textwidth}{@{}l*{9}{>{\centering\arraybackslash}X}@{}}
\toprule
Component & DeepSeek V4 Flash & DeepSeek V4 Pro & GLM 5.1 & GLM 5.2 & HY3 & Kimi K2.7 Code & MiniMax M3 & GPT-5.6 Sol & Claude Opus 5 \\
\midrule
Effect mixed logic (\%) & 81.55 & 96.43 & 95.92 & 94.05 & 79.37 & 94.76 & 94.13 & 98.57 & 76.79 \\
\midrule
Construction tokens Partial $R^2$ & \multicolumn{3}{c}{DeepSeek V4 Flash: 2.33\%} & \multicolumn{3}{c}{HY3: 0.02\%} & \multicolumn{3}{c}{Kimi K2.7 Code: 3.33\%} \\
\bottomrule
\end{tabularx}
\end{table}